\documentclass[sigconf]{acmart}

\usepackage{xcolor}
\usepackage{todonotes}
\usepackage{float}
\usepackage{array}
\usepackage{enumitem}
\usepackage{colortbl}
\usepackage{longtable}
\usepackage{epigraph} 
\definecolor{shmgreen}{RGB}{126, 166, 61}

 \newcommand{\edits}[1]{#1}
 \newcommand{\deletes}[1]{}

\setcopyright{cc}
\setcctype[4.0]{by} 

\acmConference[CHI '27]{the 2027 CHI Conference on Human Factors in Computing Systems}{May 10--14, 2027}{Pittsburgh, PA}

\begin{document}

\title[Whose Line Is It Anyway? LLM-Mediated Interaction Design in \textit{Dramamancer}]{Whose Line Is It Anyway?\\LLM-Mediated Interaction Design in \textit{Dramamancer}}

\author{Shm Garanganao Almeda}
\orcid{0000-0001-7660-313X}
\affiliation{%
  \institution{Unversity of California, Berkeley}
  \city{Berkeley}
  \state{CA}
  \country{USA}
}
\author{Tiffany Wang}
\orcid{}
\affiliation{%
  \institution{MIT}
  \city{Cambridge}
  \state{MA}
  \country{USA}
}
\author{Nicholas Jennings}
\orcid{0000-0003-0357-2920}
\affiliation{%
  \institution{Stanford University}
  \city{Stanford}
  \state{CA}
  \country{USA}
}

\author{Hongwei Zhou}
\orcid{}
\affiliation{%
  \institution{Independent Researcher}
  \city{New York}
  \state{NY}
  \country{USA}
}

\author{Yuqian Sun}
\orcid{}
\affiliation{%
  \institution{Midjourney}
  \city{San Francisco}
  \state{CA}
  \country{USA}
}

\author{Melissa Roemmele}
\orcid{}
\affiliation{%
  \institution{Independent Researcher}
  \city{San Francisco}
  \state{CA}
  \country{USA}
}

\author{Isabel Li}
\orcid{}
\affiliation{%
  \institution{Independent Researcher}
  \city{San Francisco}
  \state{CA}
  \country{USA}
}
\author{John Joon Young Chung}
\orcid{}
\affiliation{%
  \institution{Midjourney}
  \city{San Francisco}
  \state{CA}
  \country{USA}
}

\author{Yi Wang}
\orcid{}
\affiliation{%
  \institution{Independent Researcher}
  \city{Richmond}
  \state{CA}
  \country{USA}
}

\author{Max Kreminski}
\orcid{0009-0002-6268-4033}
\affiliation{%
  \institution{Cornell Tech}
  \city{New York}
  \state{NY}
  \country{USA}
}

\renewcommand{\shortauthors}{Almeda et al.}

\begin{abstract}
Incorporating LLM-driven agents into software can increase its flexibility---but the innumerable interaction trajectories made possible in \textbf{open-ended} human-agent interactions are difficult for interaction designers to anticipate and constrain. We investigate LLM-mediated open-endedness, and how designers create strategies to manage it, through a study of \textsc{Dramamancer}: a platform for playing and authoring LLM-driven interactive narratives. We analyze traces and themes from an 8-month public deployment and a 2-month \edits{first-person} engagement as a community of practice with 7 authors\edits{, including 3 authors from the development team}.  We characterize the interpretive uncertainty of human-authored, LLM-delivered storytelling, and the strategies authors develop to manage it: using deterministic tools to circumvent uncertainty, and shifting the style, scope, and abstraction level of what they attempt to control. We discuss considerations for LLM-mediated interaction design beyond interactive narrative, with insights for future systems to help designers sensemake agent behavior and author boundaries to steer open-ended interactions.
\end{abstract}



\begin{teaserfigure}
  \includegraphics[width=\textwidth]{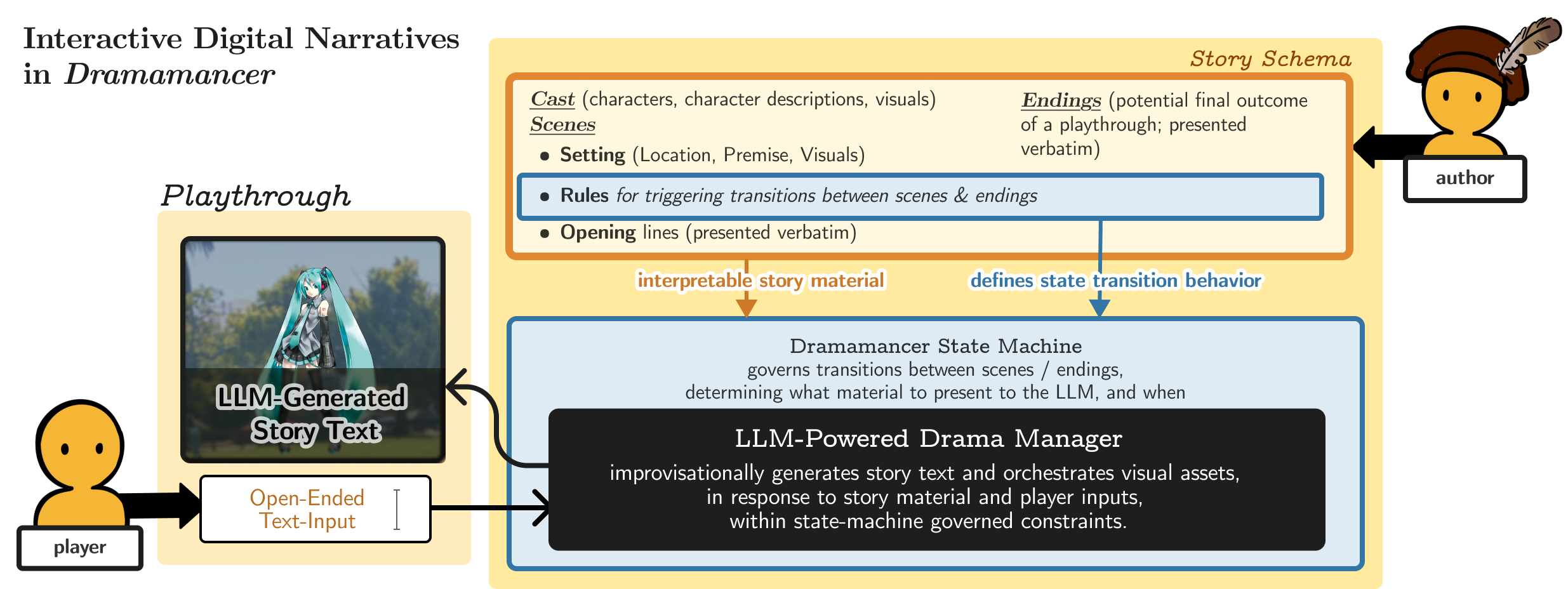}
  \caption{
How authoring and playing open-ended interactive narratives is structured in \textsc{Dramamancer}. 
Authors craft a \textbf{story schema}, a prompt program that steers the behavior of an \textbf{LLM-powered drama manager}. Authors specify a \textbf{setting,} script \textbf{scenes,} and write conditional \textbf{rules} that, when satisfied, will \textit{trigger} scene transitions. \edits{This human-authored material shapes the space of narrative possibilities, but each \textbf{playthrough} is ultimately a player-driven, LLM-mediated experience: the drama manager adapts to players' open-ended text inputs at runtime and flexibly improvises new story directions.} 
  }
  \Description{Diagram showing the components and data flow of Dramamancer, an interactive digital narrative system. On the right, an author points to a story schema box listing cast, scenes and settings, opening lines, rules for triggering transitions, and possible endings. Downward arrows from the story schema indicate that it provides interpretable story material and state transition rules to a state machine below. Within the state machine is the LLM-powered drama manager. Arrows indicate that the state machine governs how the drama manager selects and presents story material. On the left, a player sends open-ended text input; a leftward arrow leads to a playthrough panel labeled “improvisationally generated story text,” representing the narrative output shown to the player.}
  \label{fig:teaser}
\end{teaserfigure}


\maketitle

\section{Introduction}
Interaction designers today are casting LLM-driven ``agents'' in an ever-expanding variety of roles---as personal assistants, autonomous collaborators, and even as interactive storytellers that can spin user input into a coherent narrative experience. Unlike traditional interactive computational systems, these agents are \emph{open-ended}: they can flexibly adapt to a wide range of user inputs, including inputs the agent's designer never anticipated. Open-endedness, however, is a double-edged sword. When both user and agent are free to improvise, designers struggle to determine which parts of the interaction should remain open to improvisation and which should be reliably constrained. A sales agent or support bot, for example, should adapt its language to accommodate unanticipated user issues, while never making unauthorized promises. Yet prompting alone cannot reliably enforce such boundaries~\cite{InstructionInstability,Jailbroken,TensorTrust}, making agent behavior difficult to trust across interactions.

A growing set of authoring tools have emerged to help designers specify, constrain, and test agent behavior~\cite{WhyWhetherHow}, with \emph{designerly adaptation} of LLMs~\cite{DesignerlyAdaptation} emerging as a topic of particular research interest in recent years. Yet our understanding of how designers work with such a medium is limited. Because the ultimate runtime behavior of an LLM-mediated interaction is inherently nondeterministic, authoring becomes an issue of strategizing---and refining strategies---to manage uncertainty. Studying how people design and develop these strategies can provide insights for LLM-mediated interaction design processes that persist across variations in model capabilities. We ask: how do designers constrain, accommodate, and exploit uncertainty in LLM-mediated interactions?

To address this question, we study \textsc{Dramamancer}\footnote{An open source version of \textsc{Dramamancer} is available at \url{https://github.com/dramamakers/dramamancer}.}, a creativity support tool (CST) for creating LLM-mediated interactive narrative games, across both...
\begin{itemize}
    \item ...an 8-month public deployment, in which 499 users created games in \textsc{Dramamancer}, and
    \item ...a 2-month \edits{first-person} authorship study in which seven interactive narrative creators \edits{(including three members of the \textsc{Dramamancer} development team) authored, played, and reviewed playthroughs of \textsc{Dramamancer} games.}
\end{itemize} 

In \textsc{Dramamancer}, authors craft a \textbf{story schema}---a form of \emph{prompt program}~\cite{liang_promptprogramming_2025, subramonyam_prototypingprompts2025}---that specifies a space of possible narrative progressions enacted at runtime by an \textbf{LLM-powered drama manager} interacting with a human player. (We use the domain-specific terms \emph{authors}, \emph{players}, and \emph{games} throughout this paper,
while \edits{seeking to draw out implications for system designers, agent designers, agents, and end users---situating this work as a tractable case study within the broader challenge of LLM-mediated interaction design.})

Our 8-month public deployment allowed us to \edits{capture a breadth of in-situ} authoring and playing experience data in \textsc{Dramamancer} (499 users, 328 projects, 3,466 authoring traces, 1,968 playthroughs). \edits{Meanwhile, our more focused, 2-month authorship study targeted analytical depth. Our community of authorial practice consisted of four interactive narrative authors recruited for the study (whom we reference as A1-A4 in this paper) and three members of the \textsc{Dramamancer} development team (D1-D3); this community created and discussed 28 games and 869 playthroughs\footnote{This includes both self-playtests (i.e., authors' playthroughs of their own games) and playthroughs from public deployment players external to the authorship study.}
over the course of two months. This first-person engagement allowed us to closely characterize and interrogate the experience of authoring and playing games in \textsc{Dramamancer}, collectively analyzing our strategies, struggles, and broader takeaways. All participants in the authorship study contributed to the data analysis, synthesis, and write-up of this research, and are accordingly included as authors of this paper.}



We find that authors build up LLM-mediated interactions by iteratively probing to sensemake the system's behavior, then refining the prompt program to strategically steer it.
Authors developed several adaptive strategies for managing uncertainty around LLM behavior: they \emph{constrained} it by using deterministic affordances;
\emph{accommodated} it by relinquishing control over prose, pacing, and player choice (sometimes experiencing this as a loss of authorship); and increasingly \emph{exploited} it,
\edits{leveraging the medium-specific characteristics of LLMs to extrapolate from high-level premises or afford language-based mechanics.} 
\edits{Our results corroborate and extend findings from shorter-term lab studies with less experienced or less deeply involved participants (e.g., ~\cite{WhatElse,Elsewise}), showing the process by which authoring strategies evolve gradually from experienced interactive narrative designers' iterative engagement with LLM mediation; highlighting that designer strategies are shaped by engagement with how players of widely deployed LLM-mediated interactive stories naturally play; and providing new insights into where existing authoring tools for AI-mediated experiences do not yet meet author needs.}

Reviewing and discussing playthrough data also enabled us to analyze how authorial intent translated for players. In public play, only 6.8\% of game content was verbatim human-authored; players faced uncertainty about which parts of the experience reflected direct authorial intent versus ``just'' agent improvisation.

Altogether, this paper contributes:
\begin{enumerate}
    \item an empirical account of how designers develop strategies to constrain, accommodate, and exploit LLM-mediated interaction, combining a two-month community of practice with eight-month public-deployment traces;
    \item a characterization of a practice-level shift from treating the agent as an interpolator of authored beats to an extrapolator of high-level premises; and
    \item implications for agent-authoring tools that support all three adaptations, and when to refuse LLM mediation.
\end{enumerate}

\section{Background \& Related Work}

\subsection{Open-Ended Agent Interaction Design}
Designing agent interactions involves designing behaviors that unfold over time and in response to a wide range of user actions---a property we call \emph{open-endedness}. Rather than specifying each possible interaction in advance, designers shape a space of possible agent behaviors through a combination of prompts and other controls. These controls form an agent \emph{harness}: the prompts, tools, state, memory, and deterministic mechanisms that structure its behavior~\cite{ning2026codeagentharness}. Within this harness, prompts may function as \emph{prompt programs}~\cite{liang_promptprogramming_2025} that are parameterized by interaction state, invoked conditionally, or composed into multi-stage execution chains.

It is impossible for designers to fully anticipate what the LLM might generate---and therefore what the end-user will ultimately experience---under all possible conditions. This uncertainty stems in part from a number of recurring prompt design challenges that cannot be eliminated even with extensive testing ~\cite{liang_promptprogramming_2025, WhyJohnnyCantPrompt, subramonyam_bridging_2024}: 
\begin{enumerate}
    \item Prompts can be unintuitively sensitive and finicky~\cite{liang_promptprogramming_2025}: small changes in wording can have a large impact on how the agent ultimately interacts. 
    \item LLM responses are nondeterministic; models may produce an innumerably wide range of variations given the same prompt program as input.
    \item Prompt-program authors cannot directly observe (let alone control) the range of possible behaviors that will ultimately play out.
    \item Users can steer the experience in ways that are impossible for the author to fully anticipate.
    \item Prompting strategies may be model-dependent, such that techniques developed for one model or version do not reliably transfer to another~\cite{WhyJohnnyCantPrompt}.
\end{enumerate}

Because authors cannot test nor anticipate the full range of inputs that players will provide, designing interactions becomes a problem of shaping---and adapting their strategies toward---a distribution of possible interaction trajectories. To this end, existing authoring tools have aimed to help people explore desired agent behaviors and define clear roles~\cite{DialogLab}; compose systems of open-ended classifiers that detect and respond to broad classes of inputs~\cite{ClassifierAuthoring}; collectively prototype bot designs that enforce desired policies~\cite{Botender}; simulate, explore, and reshape the range of user behaviors that might arise from a particular agent design~\cite{DialogLab,Elsewise}; and enforce coherent progressions, for instance on interactive stories~\cite{Orchid,Bonsai}.

A situation wherein the space of possible options cannot be exhaustively evaluated, and the effect of one's choices cannot be directly observed, is an \textit{uncertain} situation that necessitates \textit{trust}~\cite{lee_trust_2004}.
Such uncertain situations arise whenever open-ended systems, including LLMs, are incorporated into interaction design. We use interactive narrative as a concrete setting in which to investigate the resultant dynamics of uncertainty and trust. Authors of interactive narratives take their authorship seriously, but in general the consequences of failure to appropriately restrict an agent's behavior in interactive storytelling tend to be mild, and the range of goals an author might choose to pursue in interactive storytelling is broader than in other design contexts. This enables authors to be more exploratory with their goals and techniques for shaping agent behavior, with interactive narrative authoring platforms like \textsc{Dramamancer} therefore functioning as sandboxes where authors can safely explore how to negotiate uncertainty.

\subsection{Interactive Narrative and Interactive Drama}

Interactive narrative provides a useful setting for studying how designers negotiate open-endedness while preserving authorial intent. For several decades, the field has explored a related design problem: how to craft ``drama manager'' systems that respond flexibly to players while still maintaining coherent dramatic progression~\cite{Laurel,OzProject,InteractiveDramaRyan,InteractiveDrama,CarstensdottirProgression}. Prior systems have supported authors in composing fragmentary narrative content~\cite{TheAuthoringProblem,Storylets,StoryAssembler}, intervening during play through drama managers~\cite{DramaManagementRoberts,DramaManagementChen}, and interpreting open-ended player input~\cite{PWIM,TextToDialog}. Across these approaches is a common effort to help scenario authors understand and shape open-endedness at play time---bridging limited authored content with player actions that cannot be fully anticipated~\cite{WhatElse,RiedlBulitko}.

LLMs substantially expand the potential range of narrative improvisation. Early LLM-based interactive narratives such as \emph{AI Dungeon}~\cite{AIDungeonCitizenNLP,AIDungeonMitchell,ferreira_genre_2025} treated interaction as open-ended textual continuation, largely forgoing authorial control over narrative progression. Later systems introduced additional structure. For example, \emph{1001 Nights}~\cite{1001Nights} combines LLM generation with procedural rules that detect narrative conditions and trigger state transitions, illustrating one way of preserving authored progression while retaining open-ended interaction.

More recent systems explicitly scaffold the authoring of LLM-driven agents within structured interactive experiences. \emph{Orchid}~\cite{Orchid} organizes narratives into stages whose transition conditions are interpreted by an LLM, while \emph{\textsc{Dramamancer}}~\cite{DramaLlama,DramamancerDemo,DramamancerWordplay,DramamancerI3D} allows authors to specify natural-language triggers that shape how a drama manager agent responds as an interaction unfolds. Rather than requiring authors to procedurally specify every transition, these systems use LLM interpretation to connect authored structure with open-ended interaction. The resulting agents occupy a space ``between puppet and actor''~\cite{BetweenPuppetAndActor}: authors can constrain important parts of the experience while leaving room for agents and players to improvise, delay, or deviate from anticipated trajectories. This tension makes interactive narrative a useful setting for studying how designers manage open-ended agents.

\section{Method}

To understand both how \textsc{Dramamancer} was used in practice and how authors developed strategies for managing open-endedness, we analyzed two complementary datasets: \edits{(1) eight months of authoring and play records from \textsc{Dramamancer}'s public deployment; (2) records from a two-month study with seven authors within that deployment, in which authors formed a community of practice to create games, playtest one another’s work, and reflect on their design decisions.}

\subsection{Researcher-Participant Recruitment and Positionality}
\begin{figure}
    \centering
    \includegraphics[width=0.99\linewidth]{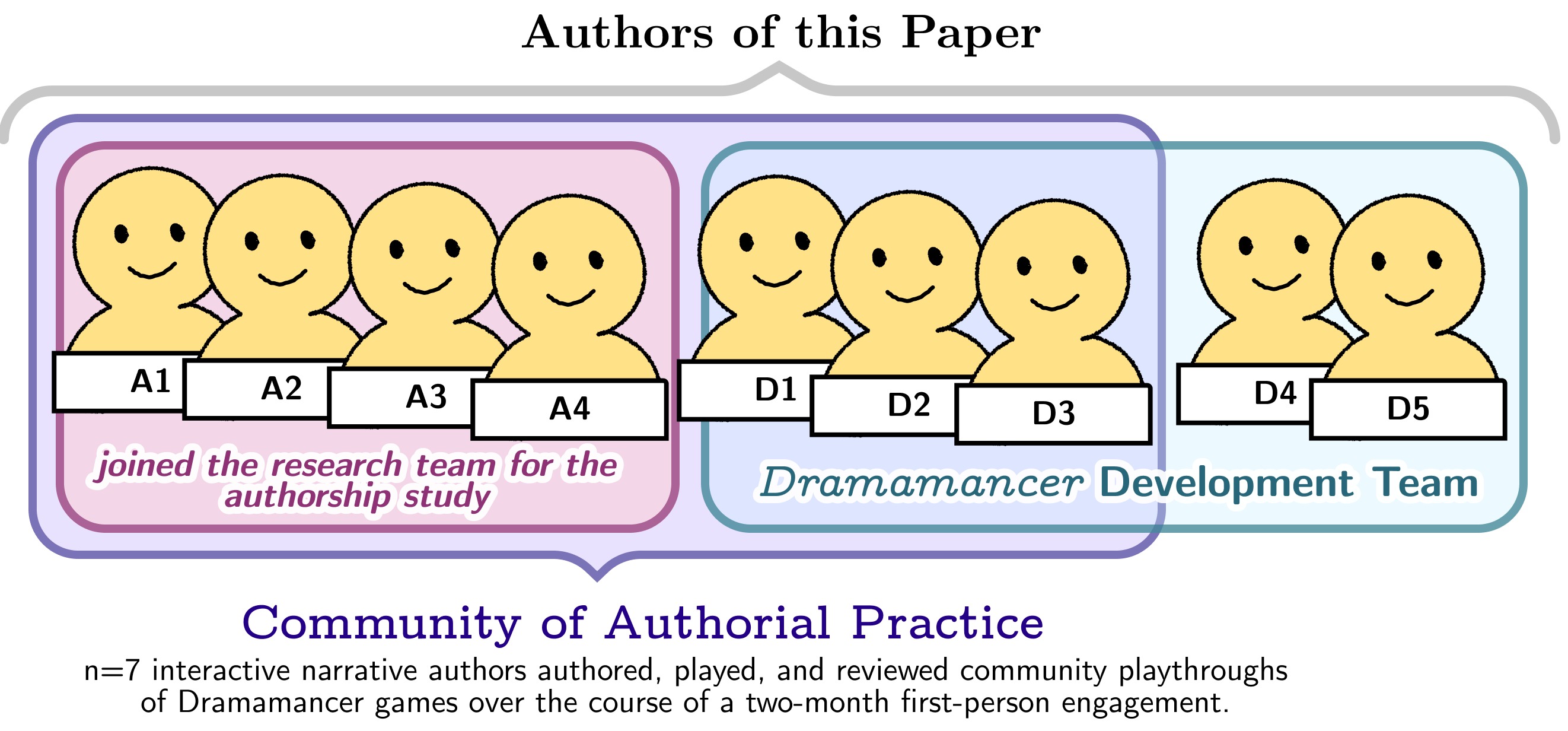}
    \caption{\edits{The ten authors of this paper are developers who worked on the \textsc{Dramamancer} system, and/or interactive narrative authors who participated in the authorship study. Our community of practice maintained continuous engagement with one another in a community Discord server over the 8-week authoring, playing, and reflection period. The other two \textsc{Dramamancer} developers (D4, D5) did not participate as authors, but were accessible and engaged with the community throughout.}}
    \Description{Nine cartoon characters arranged left to right, each with a text label below. The first four are labeled A1-A4, the next five are labeled D1-D5. A1-A4 are enclosed in a box labeled `joined the research team for the authorship study'; D1-D5 are enclosed in a box labeled `Dramamancer Development Team'. A Venn-diagram-style overlapping box, enclosing A1-A4 and D1-D3 (but excluding D4 and D5), is labeled `Community of Authorial Practice'. A text note below this label says: `n=7 interactive narrative authors authored, played, and reviewed community playthroughs of Dramamancer games over the course of a two-month first-person engagement.'}
    \label{fig:structure}
\end{figure}
Beginning in November 2025, we convened a seven-person authorship community of practice comprising \edits{three members of the 
\textsc{Dramamancer} development team (D1, D2, D3) and four external collaborators (A1}\footnote{A1 was a visiting researcher in the lab who was present for, but did not directly participate in, \textsc{Dramamancer}'s development. A2, A3, and A4 joined the team at the start of the author study.}\edits{, A2, A3, A4). 

We sought to assemble a focus group that could creatively and critically engage with \textsc{Dramamancer} at depth, inviting artists with an established practice in interactive storytelling, narrative game design, or related forms of creative writing to join the authorship study. These authors were not sampled to represent \textsc{Dramamancer} users or interaction designers. All seven \edits{of us} had experience authoring, playing, and critically analyzing interactive narratives or narrative games. 

All seven authorship study participants contributed to the data analysis, synthesis, and write-up of this research, and are accordingly included as authors of this paper.}\edits{\footnote{The 1st, 3rd, 4th, and 6th authors of this paper are A1, A2, A3, and A4, respectively. The 5th, 7th, and 9th authors of the paper are D1, D2, and D3, respectively. See ~\ref{appendix:games} for a table listing the authorship study participants by name, and the games they created.}} 
In the following sections we refer to all seven authors as participants; ``the development team'' refers specifically to the researchers who developed \textsc{Dramamancer}. The author-participants and system developers shared a Discord\footnote{https://discord.com} server during the eight-week study.

\edits{Developers' (D1-D3) authoring strategies were shaped by their insider knowledge of \textsc{Dramamancer}'s implementation and design evolution, while the}
\edits{invited narrative authors (A1-A4) were asked to begin using \textsc{Dramamancer} without much introduction to or familiarity with the tool. All authors used the system to make 1-2 games independently for the first two weeks of the engagement, before our first discussion.} Community discussion also informed bug fixes and improvements to the system during the study. The full \textsc{Dramamancer} research team \edits{(including those who joined for the authorship study) consists of} ten members, all of whom are also the authors of this paper. 

\begin{table*}[!ht]
\centering
\small
\setlength{\extrarowheight}{2pt}
\renewcommand{\arraystretch}{1.2}
\begin{tabular}{|>{\raggedright\arraybackslash}p{0.22\textwidth}|>{\raggedright\arraybackslash}p{0.72\textwidth}|}
\hline
\rowcolor[gray]{0.9}
\textbf{Researcher-Participants} & \textbf{Background Experience} \\ \hline

A1 \newline (Shm Garanganao Almeda)
& 10+ years experience authoring fiction;
  5+ years experience authoring and playing INs and narrative games, including managing and consuming recorded playthroughs of TTRPGs
\\ \hline

A2 \newline (Nicholas Jennings)
& 10+ years authoring, managing, and playing TTRPGs;
  some experience making narrative video games and playing INs, including narrative walking simulators
\\ \hline

A3 \newline (Hongwei Zhou)
& Some experience authoring short stories;
  5+ years experience authoring, playing, and studying INs, including a 1-hour branching story developed over the course of a year
\\ \hline

A4 \newline (Isabel Li)
& 10+ years experience authoring and publishing poetry, fiction, non-fiction;
  5+ years experience authoring and playing INs and narrative games, including non-linear web-based storytelling
\\ \hline

D1 \newline (Yuqian Sun)
& 5+ years experience authoring fiction;
  5+ years experience playing and creating INs and narrative games, including playing and authoring LLM-driven media
\\ \hline

D2 \newline (Melissa Roemmele)
& 5+ years experience writing poetry and short stories;
  5+ years experience playing and researching INs
\\ \hline

D3 \newline (Yi Wang)
& Some experience authoring plays;
  significant experience authoring and playing narrative games and INs, including playing and authoring LLM-driven media
\\ \hline
\end{tabular}
\vspace{4pt}
\caption{We formed a research community of authorial practice to engage with \textsc{Dramamancer}, comprising four practitioners of interactive narrative and narrative game design (A1-4) and three members of the \textsc{Dramamancer} development team (D1-3).}
\label{tab:participants}
\end{table*}

\subsection{Study Design}
We used a practice-based Research-through-Design approach~\cite{candy2018practice}, interleaving authoring and playtesting with interaction criticism~\cite{Bardzell2008InteractionCriticism}. We drew from extended creativity-support studies, e.g., the study of Phraselette~\cite{Phraselette} and the artistic practice study of ArtKrit~\cite{ArtKrit}, where researchers created art alongside participants in a community of practice. We organized recurring sessions to discuss how \textsc{Dramamancer} usage patterns evolved over time and to collectively interpret and reflect on the system in relation to participants' design practices. The sustained community setting allowed us to observe changes in practice around a novel creativity support tool and support participants in articulating judgments through concrete encounters with their own, and one another's, games. Our study also draws on the notion of \emph{formative situations}~\cite{FormativeSituations} and ecosystemic views of creativity support~\cite{CreativitySupportiveEcosystems}, treating collective sensemaking, cross-playtesting, and ongoing community interaction as part of the conditions through which new design practices emerged.
\begin{figure*}
    \centering
    \includegraphics[width=0.99\linewidth]{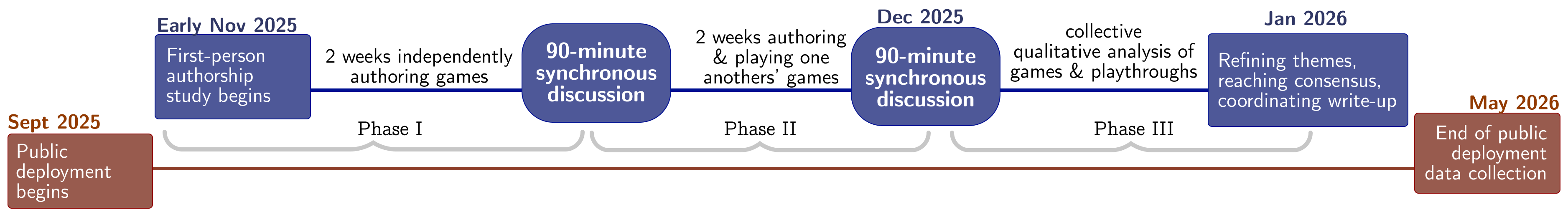}
    \caption{\edits{Timeline of the first-person authorship study (seven author-participants over 8 weeks, from Nov 2025-Jan 2026) and the overlapping public deployment (during which we collected data from 499 users over 8 months).}}
    \Description{Two timelines showing how the first person authorship study (above) overlaps with the public deployment (below) and how they were structured. The authorship study timeline begins with Phase 1 in early November 2025, followed by two weeks spend independently authoring games, then a 90 minute synchronous discussion. Phase 2 then commences after this, with 2 weeks authoring and playing one anothers' games, followed by box denoting another 90 minute synchronous discussion labeled 'December 2025'. Then, Phase 3 consists of collective qualitative analysis of games and plathroughs, and concludes with a box labeled January 2026 that says, Refining themes, reaching consensus, coordinating write-up. The public deployment timeline underneath shows that the public deployment begins in September 2025, then ran until May 2026, the end of the public deployment data collection. }
    \label{fig:timeline}
\end{figure*}

\subsection{Data Collection}

\begin{figure*}
    \centering
    \includegraphics[width=\linewidth]{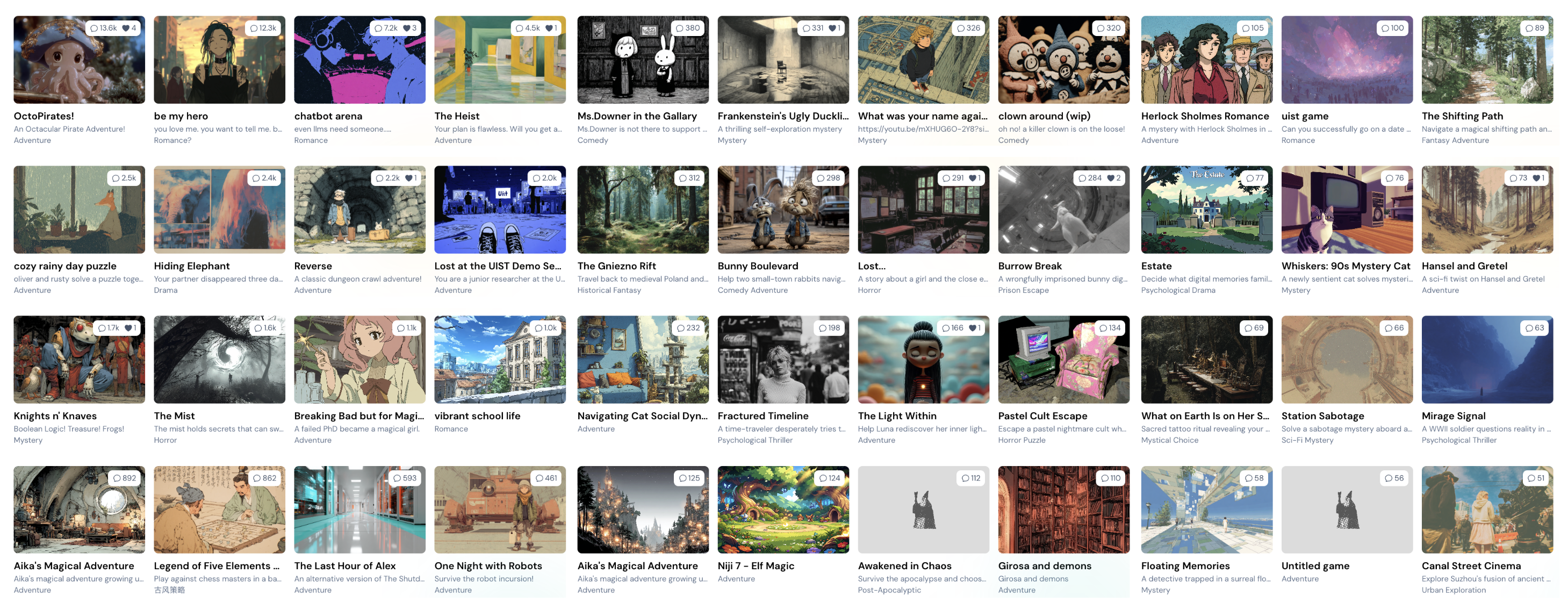}
    \caption{\textsc{Dramamancer} users created hundreds of projects during the eight-month public deployment of the system, spanning a wide variety of genres, visual styles, and narrative structures.}
    \Description{A tight grid of thumbnails showing representative header images, titles, and genre descriptions for a large number of user-created \textsc{Dramamancer} games. 44 games are visible, with a wide variety of visual styles and genres represented.}
    \label{fig:games}
\end{figure*}

We collected telemetry from the public \textsc{Dramamancer} deployment over approximately eight months (September 2025 through May 2026). Users could author games (see Fig.~\ref{fig:games}) and play games published by others \edits{(including the games created as part of the authorship study that participants chose to make public)}. \edits{The interface allows players to browse published games, searching by title, description, or genre, or follow a shared game link. Of the 328 saved projects, 55 were public at the time of analysis. The median number of playthroughs per public project was 9 (IQR 2.5--26.5, range 0--177), including author self-playtests.}

Across 499 users and 328 games, \textsc{Dramamancer} logged 3,466 authoring traces and 1,968 playthroughs, including playthrough text, activated rules, scene transitions, and the story schema snapshot at play time. \edits{Of 499 registered accounts, 121 created at least one game and 316 played at least one game, with 115 accounts doing both. Of the 592 non-self playthroughs, 46 came from the three study developers, 41 from the four other study authors, and 505 (85.3\%) from 272 accounts outside the seven-author study cohort. Across the 28 study games, authors created between 1 and 14 scenes per game (median 3), and games contained a median of 4 characters and 9 rule entries (See Fig.~\ref{fig:game-diversity-control}). The games themselves varied in premise: in \textit{be my hero}, the player tries to save a love interest in a time loop, while in \textit{people watching}, the player sits in a park and observes passersby improvised by the model.}

Our two-month (approximately eight-week) authorship study overlapped with the public deployment (November through December 2025). 
Each of the seven author-participants created three to six narratives, producing 28 games over the course of the study. \edits{These study games accounted for 1,534 of the deployment's 3,466 authoring traces (44.26\%) and 869 of its 1,968 playthroughs (44.16\%).}
\edits{See Fig. \ref{fig:timeline} for an overview of the studies and their structure. Our authorship study consisted of three phases, interspersed with 90-minute synchronous (recorded and transcribed) discussions in which we critically reflected and collectively synthesized our experiences.
In Phase I, participants authored narratives and encountered the \textsc{Dramamancer} system independently. In Phase II, participants played each others' games authored in Phase I, while authoring new experiences informed and inspired by each others' strategies. In Phase III, we began compiling data and conducted the collective qualitative analysis that we describe in the next subsection.
}

\subsection{Data Analysis}

Public-deployment telemetry was collected from ordinary use of the live system; we report aggregated measures and excerpt playthroughs of study games, and we do not identify external users.
\edits{To analyze player behavior, we used the 592 non-self playthroughs across 34 games. For the analysis of iterative authoring, we counted each author's logged actions on their own study games, and, to examine playtesting cadence, we counted authoring traces between consecutive self-playtests of the same game.} We classified \texttt{verbatim} opening and ending lines as human-authored and other non-player text as LLM-mediated. Parenthesized inputs counted as selected suggestions (96.7\% matched a preceding hint, compared with 0.4\% of other inputs). Scene transitions and endings counted as story-state changes. Rule-free runs measured the longest span without an activated rule; rule coverage measured the proportion of rules in visited scenes that fired. We classified authoring traces as revisions (\texttt{updated}) or additions (\texttt{added}/\texttt{created}); an edit--test run ended when an author self-playtested the edited game.

Our qualitative analysis followed a reflexive, inductive thematic analysis approach~\cite{braunclarkeRTA2006}. 
\edits{Before and after each phase of the authorship study, we} convened for four synchronous discussions that lasted approximately 1.5--2 hours each. Discussions were recorded and transcribed.
 We collected a qualitative corpus comprised of discussion transcripts and associated meeting notes, Discord reflections produced during the study, the 28 story schemas and their revisions (containing the authored material for each of our games), and playthrough excerpts
\edits{ (including self-playtests, playthroughs of each others' games, and playthroughs of our games created by external users in the public deployment). During Phase III (See Fig. \ref{fig:timeline}) we centralized this data into a collaborative digital whiteboard. After the end of the public deployment period in May 2026, we revisited the data to incorporate newer playthrough data from public users playing our games.}

All seven author-participants took part in analysis, openly coding the shared corpus with digital highlighting and post-its, then collaboratively clustered codes around recurring experiences, tensions, and changes in authoring strategies to identify candidate themes. 
\edits{The fourth author also used deployment traces to measure how often behaviors the authors discussed occurred during play, including how often players selected a generated suggestion or continued playing without activating a rule.}
\edits{We iteratively refined these themes asynchronously (using the digital whiteboard and our Discord server) and in our fourth synchronous discussion, developing them into the Findings sections below.}



\subsection{Model and Runtime Configuration}

During deployment, \textsc{Dramamancer} used Claude Sonnet 4 with a fixed runtime configuration (\texttt{claude-sonnet-4-20250514}). Separate calls generated narration (temperature 0.5), suggested player actions (0.7), and evaluated rule conditions (0.1), with a 1,000-token output limit. Prompts incorporated fixed instructions, the story schema, current state, prior playthrough text, and latest player input. Our empirical findings therefore reflect the ``grain'' of this particular model, prompt architecture, and sampling configuration, while our discussion abstracts from these particulars toward broader design implications for open-ended LLM-mediated interaction.
\subsection{Limitations}
Our findings concern one model configuration (Claude Sonnet 4) accessed through a particular implementation of \textsc{Dramamancer}'s harness system design. As a result, some of the specific strategies authors developed for working with the system may be symptomatic of this particular situation, \edits{and may not readily transfer to other models and authoring systems.} Our longitudinal corpus comes from a small group of seven author-participants, three of whom were \textsc{Dramamancer} developers---all of whom were oriented toward interactive digital narrative as an artistic practice, and are credited as authors on this paper. \edits{We chose to embrace reflexivity in our methods, actively examining how our sensibilities as IDN authors and HCI researchers played a role in our data collection and analysis---but readers should consider how our findings reflect the sensibilities of our domain, and our incentives as researchers.} Public-deployment traces broadened the behavioral evidence across players with more varied backgrounds in both interactive narrative and LLM mediation, but, as we did not interview external players, claims about their experience remain inferential.

This work was conducted at a small company with no formal IRB. We followed company policies governing the collection and use of user data. This included having participants sign an informed consent agreement; they were free to withdraw from the study or withdraw their data from inclusion at any point.


\section{\textsc{Dramamancer}}
\begin{figure*}
    \centering
    \includegraphics[width=0.64\linewidth]{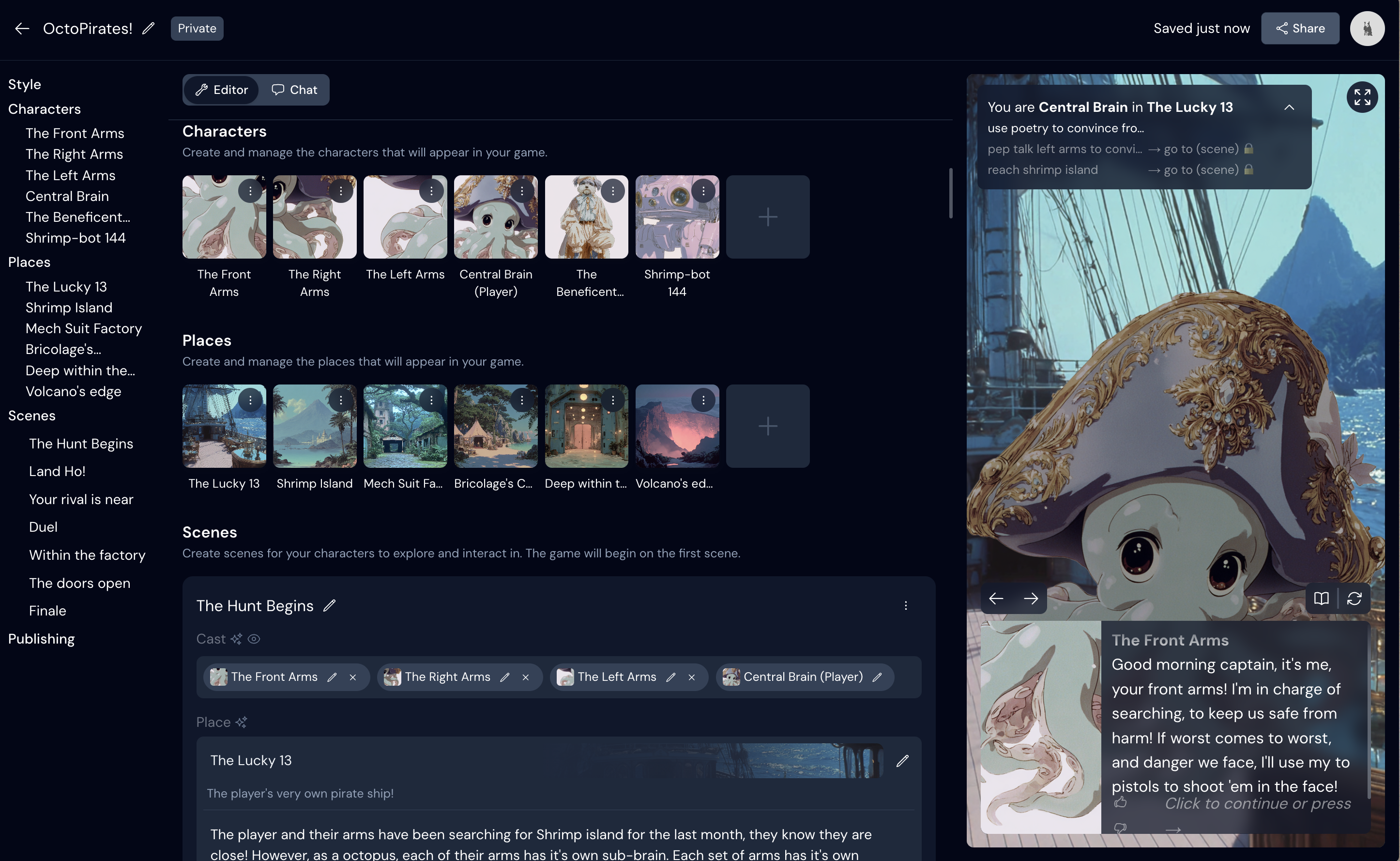}
    \includegraphics[width=0.352\linewidth]{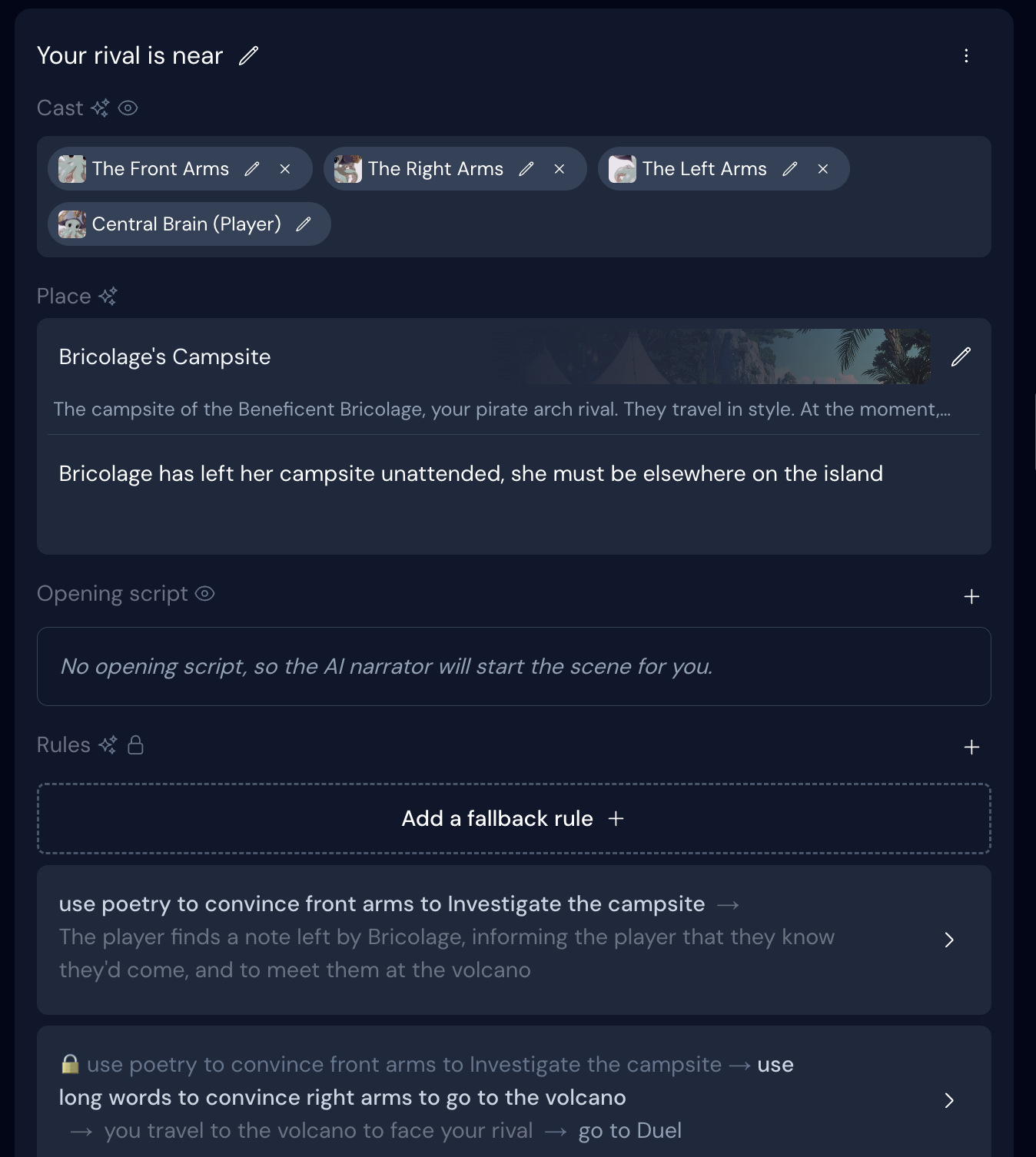}
    \caption{\textsc{Dramamancer}'s authoring interface showing A2's \textit{OctoPirates}. Left: the project story schema editor and embedded playtest. Right: the scene editor for specifying the cast, location, opening text, and transition rules.}
    \Description{Two screenshots of \textsc{Dramamancer}. The full editor shows a project outline, character and place lists, and an embedded playtest. The scene editor shows fields for the scene name, cast, location, opening text, and transition rules.}
    \label{fig:octopirates}
\end{figure*}

\textsc{Dramamancer}~\cite{DramamancerDemo,DramamancerWordplay,DramamancerI3D} is a system that allows human \textbf{authors} to design \textbf{story schemas} that specify how a ``drama manager'' agent should mediate an interactive narrative. A schema organizes natural-language style instructions, character and place descriptions, and story scenes containing \textbf{events}. At runtime, these materials are combined with the current story state and player input to guide line-by-line generation. Authors shape a space of possible narratives instead of scripting every line or branch directly (Fig.~\ref{fig:teaser}).

A scene specifies its cast and location, an optional opening presented verbatim, and \textbf{rules} structured as storylets~\cite{Storylets}. Each rule pairs a natural-language \textbf{condition} with an \textbf{outcome}: the agent judges whether the condition has been met, after which the outcome guides subsequent generation and may initiate a scene transition or ending. For example, a rule might specify that if \emph{the player asks Amaya to see a movie} $\rightarrow$ \emph{Amaya excitedly agrees}, after which the story transitions to a movie-theater scene. Authors may also create \textbf{fallback rules} that fire after a fixed number of player action turns (e.g., \emph{after 5 turns} $\rightarrow$ \emph{Amaya walks away, bored}) and text presented verbatim once the player has reached a defined ending state. Whether a rule fires and what content gets generated remain LLM-mediated; fallback timing, state transitions after a rule triggers, and verbatim text provide deterministic scaffolding.

\begin{figure}
    \centering
    \includegraphics[width=0.99\linewidth]{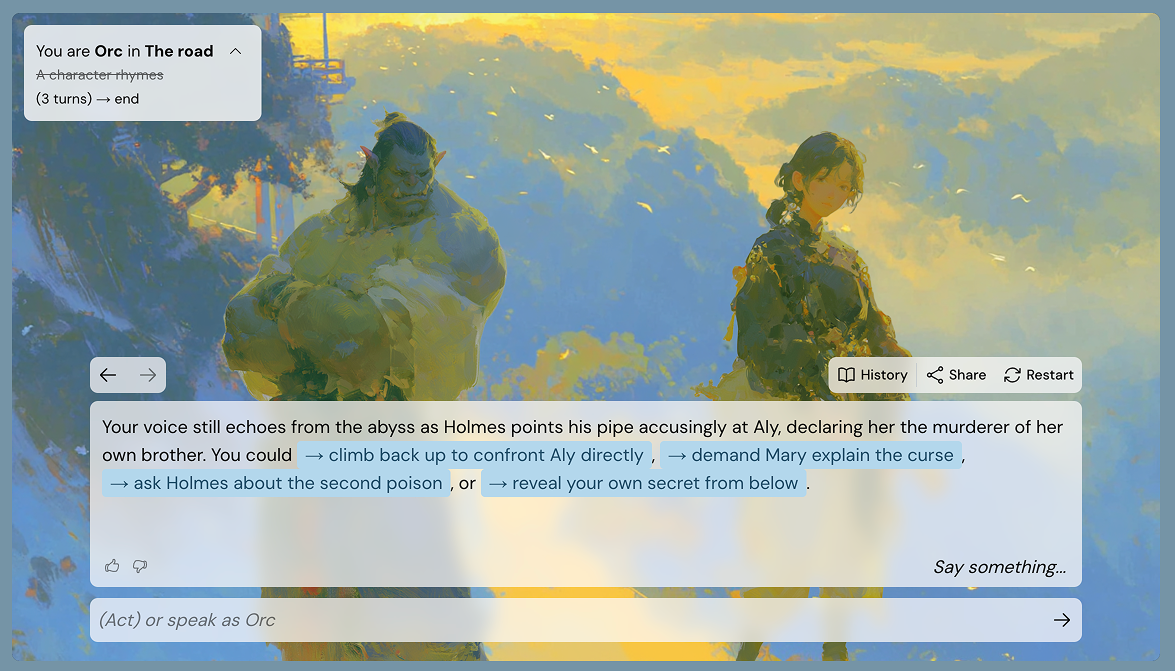}
    \caption{\textsc{Dramamancer}'s play interface. At pauses in generated narration, players can choose a highlighted suggested action or freely describe what their character says or does. The upper-left panel shows the current character, scene, and rule trigger-condition state; to prevent spoilers, non-fallback and already-triggered rules are blurred (not shown).}
    \Description{A \textsc{Dramamancer} playthrough with an orc and a human character against a painted forest background. The narration describes Holmes accusing Aly of murder and presents four highlighted action suggestions. An open-ended field below invites the player to act or speak as the orc. A panel in the upper left identifies the player character and scene and displays rule information; History, Share, and Restart controls appear above the narration.}
    \label{fig:playing}
\end{figure}

Players experience each game through a visual-novel interface~\cite{WhatIsAVisualNovel}. The drama manager generates narration or dialogue and periodically pauses for player input (Fig.~\ref{fig:playing}). Unlike other characters, the player character is not controlled directly by the drama manager; their actions are supplied by the player, either through free-form input or by selecting an LLM-generated suggestion. Triggered rules guide subsequent generation and may transition to another scene or end the game. The authoring interface embeds this same play experience and lets authors restart a run, jump between scenes, and inspect satisfied conditions, supporting rapid cycles of editing and playtesting (Fig.~\ref{fig:octopirates}). 
Each playthrough of a game is a unique instantiation of the designed narrative, and both the author-participants and users in the broader online community made their playthroughs available for other players and the authors to read and replay. This allowed authors to see what choices and story branches players were experiencing in their published games.

\section{Findings}
Drawing on public-deployment telemetry and thematic analysis of the longitudinal study corpus, we examine how open-ended play diverged from authored structure and how author-participants adapted their practices in response.

\subsection{Playing with Open-Endedness}
\subsubsection{LLM Mediation is Dearthy and Uncertain}\label{sec:dearthiness}
Across 592 non-self playthroughs of 34 games, only 6.8\% of non-player text was presented verbatim from human-authored opening or ending lines; the remaining 93.2\% was generated through LLM mediation, although the games' schemas contained approximately 25,900 human-authored words. While the LLM-generated text is steered by human-authored material, nearly all text encountered in play (besides lines explicitly designed to present verbatim) is re-interpreted (often with extrapolation) by the agent. This creates a condition that prior work characterizes as a ``dearth of the author''~\cite{kreminski_dearth_2024, kreminski_endless_2025}. Players often skipped generated passages to reach the next input, uncertain whether they were ignoring unauthored filler or text that simply did not change story state:


\begin{quote}
    ``The LLM is kind of obfuscating things. It gives blocks of text you don’t care about.'' ---A2 
\end{quote}


When author-participants played each other's games, they described uncertainty about whether generated passages reflected the original author's design or if it was improvised by the agent on the spot. A2 asked, ``What does `playing along' mean in \textsc{Dramamancer}? As a player, it's hard to determine developer intent.'' 
\edits{In some cases, the hand-authored text directly clashed with the improvised direction of the narrative. For instance, in}
\textit{be my hero}, A1 designed a game that is meant to trap the player in an endless time loop, unless they give up on pursuing their love interest, a character named Amaya.
In one playthrough, the agent invented an ``impossible door'' through which the player and Amaya apparently escape. After narrating this alternative ending, the system immediately displayed the following ending line, pre-authored by A1 and presented verbatim:

\begin{quote}
    \textit{And as you both step toward that impossible door, hand in hand, the weight of repetition finally lifts from your shoulders... 
    \\
    END: you hesitate for a moment too long -- and lose sight of Amaya in the crowd.}
    \\
    ---excerpt from a playthrough of A1's \textit{be my hero}
\end{quote}


Deployment traces reveal that generated suggestions strongly channeled recorded player action. Of 1,062 player inputs, 856 (80.6\%) selected an LLM-generated suggestion and 206 (19.4\%) were freely typed. Suggested inputs were associated with more rule-trigger activations (44.5\% vs.\ 20.9\%) and story-state changes (31.0\% vs.\ 15.0\%). This partially reflects how suggestions are generated: the narrator is prompted to hint at untriggered rules in the scene, steering players toward actions likely to progress their story state.

Play often extended beyond and outside the human-authored story structure. Fifty-seven non-self playthroughs (9.6\%) contained at least three consecutive player inputs without any rules activating, and 18 (3.0\%) contained at least five such turns. The longest run of ``unscripted play'' occurred in a non-self playthrough of \textit{The Heist}: across 113 lines and 16 player inputs, the player character left the room where they could possibly trigger the scene's two rule conditions (``surrender the paintings'' or ``destroy the evidence'') into an agent-improvised conspiracy plot, featuring an auction house scene, a chase scene, and new characters that the original author did not specify. Five of the 16 choices selected by the player in this playthrough were LLM-generated suggestions, showing that both open-ended player text input, and the agent's own suggestions, facilitated this ``out-of-bounds'' story trajectory.


\label{sec:openEndedPlay}
\subsubsection{Authors Iteratively Sensemake Boundary-Setting Strategies}

Participants carried expectations from conventional interactive narrative authoring into \textsc{Dramamancer}. They initially tried to control prose, set the pace and timing of consequential choices, and get characters to keep secrets or dramatically foreshadow future events. To authors' frustration, their narrative intentions were re-interpreted, often unfaithfully, by the agent at runtime. 
For A3 
and A4, 
 relinquishing prose-level control was experienced as a loss of valued creative practice:
\begin{quote}
     ``I feel
     some of my agency being automated away. It's become a pure sense of loss that I don't get the opportunity to think more about my prose.'' ---A3
\end{quote}



\begin{figure*}
    \centering
    \includegraphics[width=0.34\linewidth]{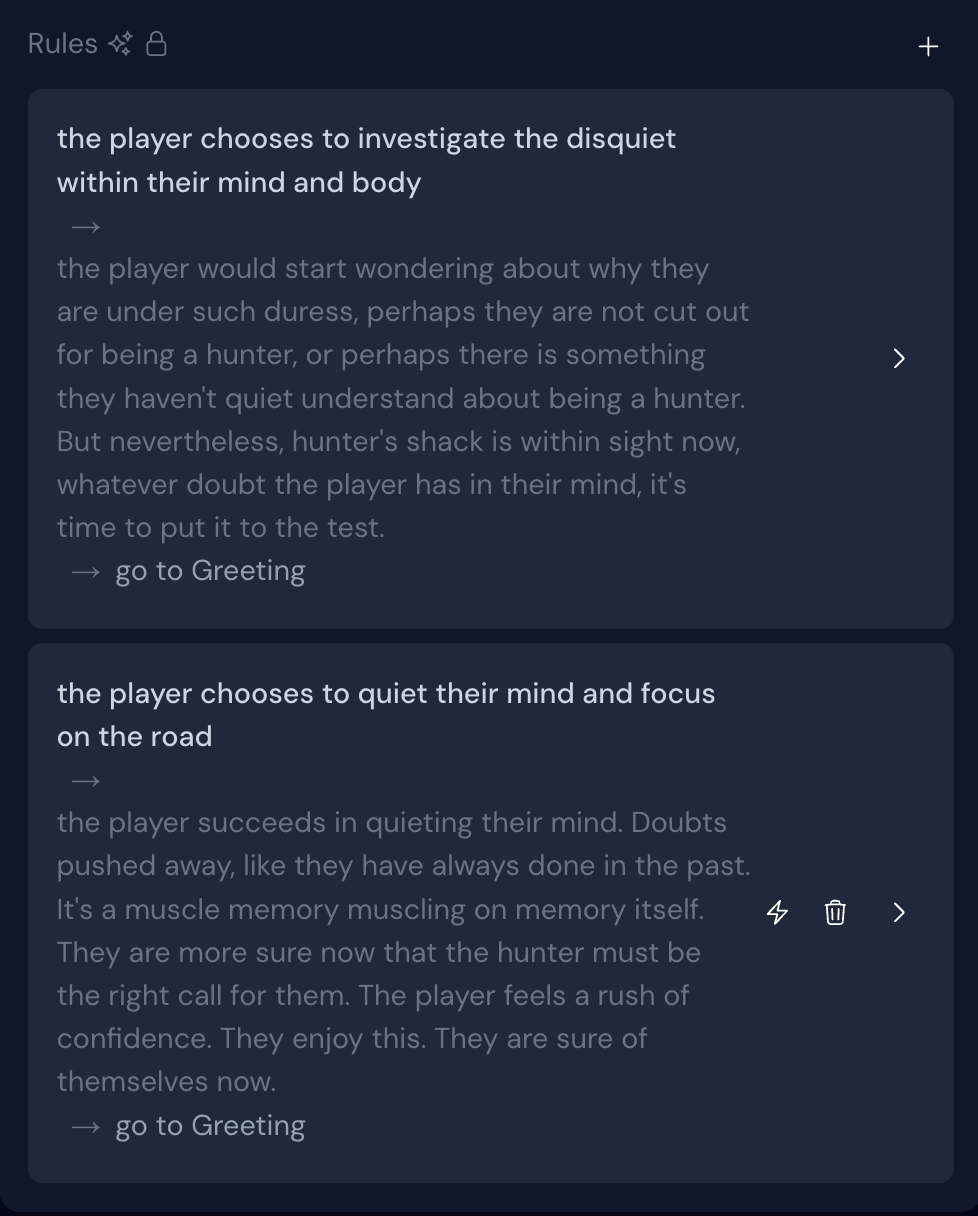}
    \includegraphics[width=0.65\linewidth]{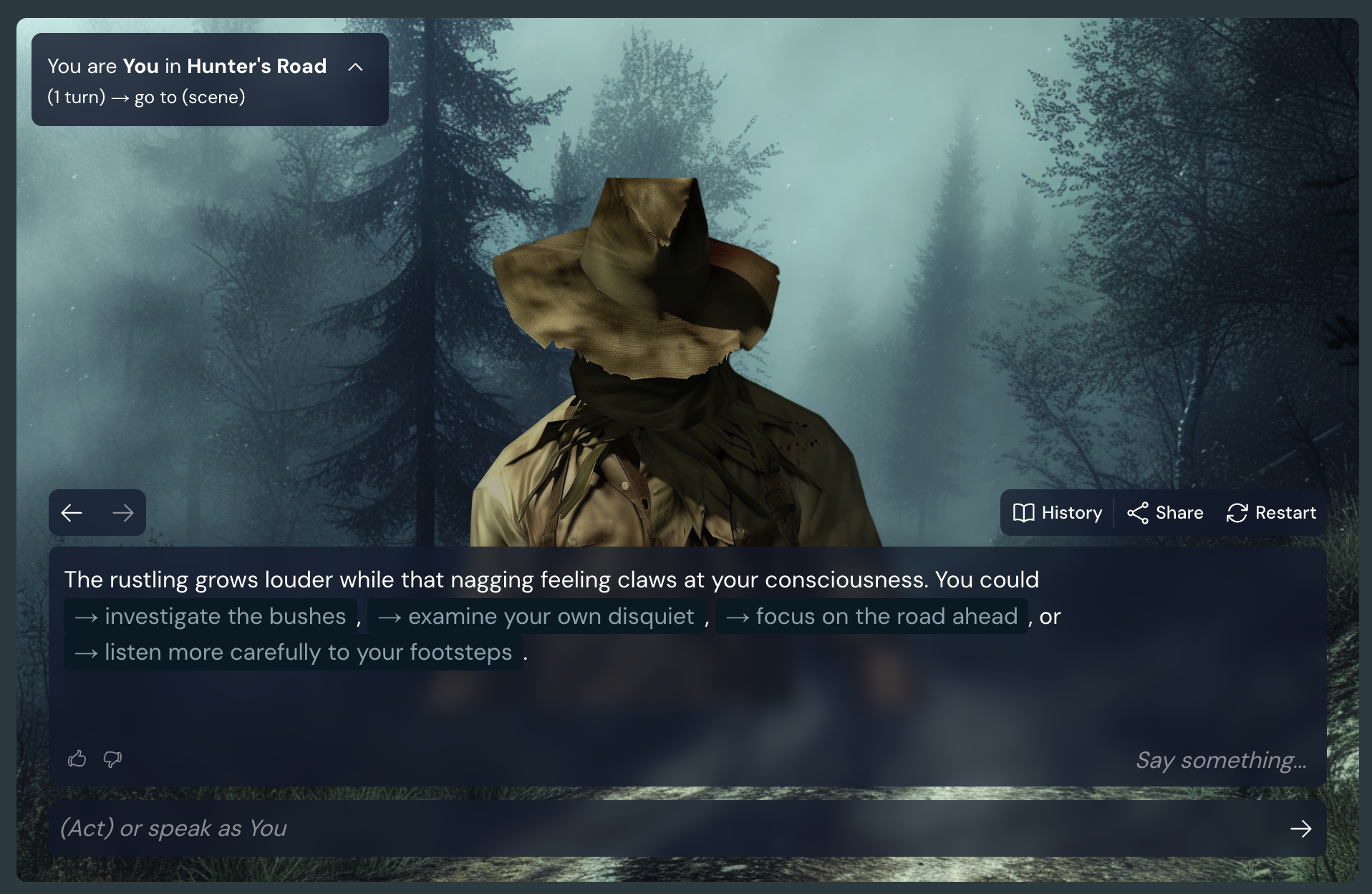}
    \caption{A3 intended two authored rules (left) to present a thematically meaningful choice in \textit{The Mist}. During play (right), additional LLM-generated suggestions appeared alongside them and could redirect players away from the intended choice.}
    \Description{The left panel shows two authored \textsc{Dramamancer} rules representing a choice to confront or avoid a monster. The right panel shows a playthrough in which several additional generated actions are presented alongside those authored possibilities.}
    \label{fig:TheMist}
\end{figure*}


Authors made sense of the story spaces they were crafting, and of the system's capabilities, through tight edit--test iterations, including reviewing other community members' playthroughs.

Authors repeatedly conducted playtests, even after making only minor revisions to schema prompts and rule conditions, repeatedly probing not only the impact of their edits, but also to gain a sense of what the system could be trusted to do.
Of the 1,534 playthroughs conducted by author-study participants, 67\% represented playing after making a revision to the story schema.
A median of two schema edits separated self-playtests of the same game (Q1=1, Q3=3; $n=299$ runs across 46 projects, including the 28 study games).

Repeated failures helped participants recognize the systems' limitations and tendencies. In three early mystery-oriented games, A4 found that they were unable to ``instruct'' the system to keep secrets or maintain suspense:
\begin{quote}
``The first time I used the LLM, I assumed it was smarter, or had more control than it did... I was trying to hide certain `critical clues' for the mystery... I ran into the obstacle that the LLM is not good at keeping secrets. [...] Similarly, I realized that it doesn't really follow `meta' instructions.'' ---A4
\end{quote}
In A3's \textit{The Mist}, generated suggestions appeared alongside two deliberately authored choices intended to express the protagonist's internal struggle (Fig.~\ref{fig:TheMist}). Players often selected the generated choices, steering the story away from branches A3 had carefully crafted---bringing them to feel that their intent had been ``drowned out''. A3 ultimately abandoned this particular technique to explore other options.

\subsection{Strategies for Managing Uncertainty}

\begin{figure*}[t]
    \centering
    \begin{minipage}[t]{0.24\textwidth}
        \centering
        \textbf{(a) Structural elements}\\[0.5em]
        \begin{tikzpicture}[x=0.19cm,y=0.46cm]
            \foreach \y in {1,...,7} \draw[gray!20] (0,\y) -- (14.5,\y);
            \draw[->] (0,0) -- (15,0);
            \foreach \x in {0,5,10,14} {
                \draw (\x,0) -- (\x,-0.12) node[below] {\x};
            }
            \foreach \label/\y in {A1/7,A2/6,A3/5,D1/3,A4/4,D2/2,D3/1} {
                \node[anchor=east] at (-0.8,\y) {\label};
            }
            \foreach \x in {5,7,14,3,4} \fill (\x,7) circle (2pt); 
            \foreach \x in {7,10,4,2,4} \draw (\x,7) circle (2.8pt); 
            \foreach \x in {5,7,4,4,3} \fill (\x,6) circle (2pt);
            \foreach \x in {7,6,4,8,3} \draw (\x,6) circle (2.8pt);
            \foreach \x in {4,1,4} \fill (\x,5) circle (2pt);
            \foreach \x in {7,3,5} \draw (\x,5) circle (2.8pt);
            \foreach \x in {3,5,2} \fill (\x,3) circle (2pt);
            \foreach \x in {3,4,2} \draw (\x,3) circle (2.8pt);
            \foreach \x in {2,1,3,2,11,1} \fill (\x,4) circle (2pt);
            \foreach \x in {7,12,10,3,6,1} \draw (\x,4) circle (2.8pt);
            \foreach \x in {1,2,3} \fill (\x,2) circle (2pt);
            \foreach \x in {6,4,3} \draw (\x,2) circle (2.8pt);
            \foreach \x in {1,1,1} \fill (\x,1) circle (2pt);
            \foreach \x in {3,4,4} \draw (\x,1) circle (2.8pt);
            \begin{scope}[shift={(0cm,-1.15cm)}, x=1cm, y=1cm]
                \fill (0,0) circle (2pt);
                \node[anchor=west, xshift=6pt, inner sep=0] at (0,0) {scenes};
                \draw (1.5,0.03) circle (2.8pt);
                \node[anchor=west, xshift=6pt, inner sep=0] at (1.5,0.03) {characters};
            \end{scope}
        \end{tikzpicture}
    \end{minipage}
    \hfill
    \begin{minipage}[t]{0.24\textwidth}
        \centering
        \textbf{(b) Schema word count}\\[0.5em]
        \begin{tikzpicture}[x=0.00095cm,y=0.46cm]
            \foreach \y in {1,...,7} \draw[gray!20] (0,\y) -- (3400,\y);
            \draw[->] (0,0) -- (3500,0);
            \foreach \x/\lab in {0/0,1000/1k,2000/2k,3000/3k} {
                \draw (\x,0) -- (\x,-0.12) node[below] {\lab};
            }
            \foreach \x in {2020,2959,3226,835,664} \fill (\x,7) circle (2.2pt);
            \foreach \x in {693,1953,753,1123,677} \fill (\x,6) circle (2.2pt);
            \foreach \x in {1642,415,1523} \fill (\x,5) circle (2.2pt);
            \foreach \x in {925,404,209} \fill (\x,3) circle (2.2pt);
            \foreach \x in {280,295,355,378,36,122} \fill (\x,4) circle (2.2pt);
            \foreach \x in {349,467,552} \fill (\x,2) circle (2.2pt);
            \foreach \x in {325,1190,1196} \fill (\x,1) circle (2.2pt);
        \end{tikzpicture}
    \end{minipage}
    \hfill
    \begin{minipage}[t]{0.24\textwidth}
        \centering
        \textbf{(c) Rule-related authoring traces}\\[0.5em]
        \begin{tikzpicture}[x=0.052cm,y=0.46cm]
            \foreach \y in {1,...,7} \draw[gray!20] (0,\y) -- (58,\y);
            \draw[->] (0,0) -- (61,0);
            \foreach \x in {0,15,30,45,60} {
                \draw (\x,0) -- (\x,-0.12) node[below] {\x};
            }
            \foreach \x in {0,46,23,1,0} \fill (\x,7) circle (2.2pt);
            \foreach \x in {20,54,14,18,4} \fill (\x,6) circle (2.2pt);
            \foreach \x in {27,20,28} \fill (\x,5) circle (2.2pt);
            \foreach \x in {2,0,0} \fill (\x,3) circle (2.2pt);
            \foreach \x in {1,3,10,2,1,1} \fill (\x,4) circle (2.2pt);
            \foreach \x in {3,13,13} \fill (\x,2) circle (2.2pt);
            \foreach \x in {2,26,3} \fill (\x,1) circle (2.2pt);
        \end{tikzpicture}
    \end{minipage}
    \hfill
    \begin{minipage}[t]{0.24\textwidth}
        \centering
        \textbf{(d) Rule coverage}\\[0.5em]
        \begin{tikzpicture}[x=0.029cm,y=0.46cm]
            \foreach \y in {1,...,7} \draw[gray!20] (0,\y) -- (96,\y);
            \draw[->] (0,0) -- (104,0);
            \foreach \x in {0,25,50,75,100} {
                \draw (\x,0) -- (\x,-0.12) node[below] {\x\%};
            }
            \draw[dashed,shmgreen!80!black] (52,0.3) -- (52,7.45);
            \foreach \x in {88.9,70.7,46.2,50.0} \fill (\x,7) circle (2.2pt);
            \foreach \x in {66.7,42.9,45.5,53.3,55.6} \fill (\x,6) circle (2.2pt);
            \foreach \x in {78.9,88.9,55.6} \fill (\x,5) circle (2.2pt);
            \foreach \x in {50.0,0.0,0.0} \fill (\x,3) circle (2.2pt);
            \foreach \x in {100.0,50.0,80.0,16.7,0.0,50.0} \fill (\x,4) circle (2.2pt);
            \foreach \x in {83.3,87.5} \fill (\x,2) circle (2.2pt);
            \foreach \x in {0.0,70.0,33.3} \fill (\x,1) circle (2.2pt);
        \end{tikzpicture}
    \end{minipage}
    \caption{Diversity in authoring across the 28 study games. Each point represents one game, grouped into rows by author. (a) Smaller filled points show scene counts, smaller open points show character counts. (b) Human-authored words in the story schema, including prompts and verbatim text. (c) Authoring traces that added, updated, or deleted rules. (d) The share of written rules that fired in at least one playthrough. The dashed line marks the 52\% median among the 26 played games (two unplayed games are omitted).}
    \Description{Four aligned dot plots grouped by seven authors show scene and character counts, authored schema words, authoring traces, and observed rule-trigger coverage for 28 study games. The games vary widely on every measure.}
    \label{fig:game-diversity-control}
\end{figure*}
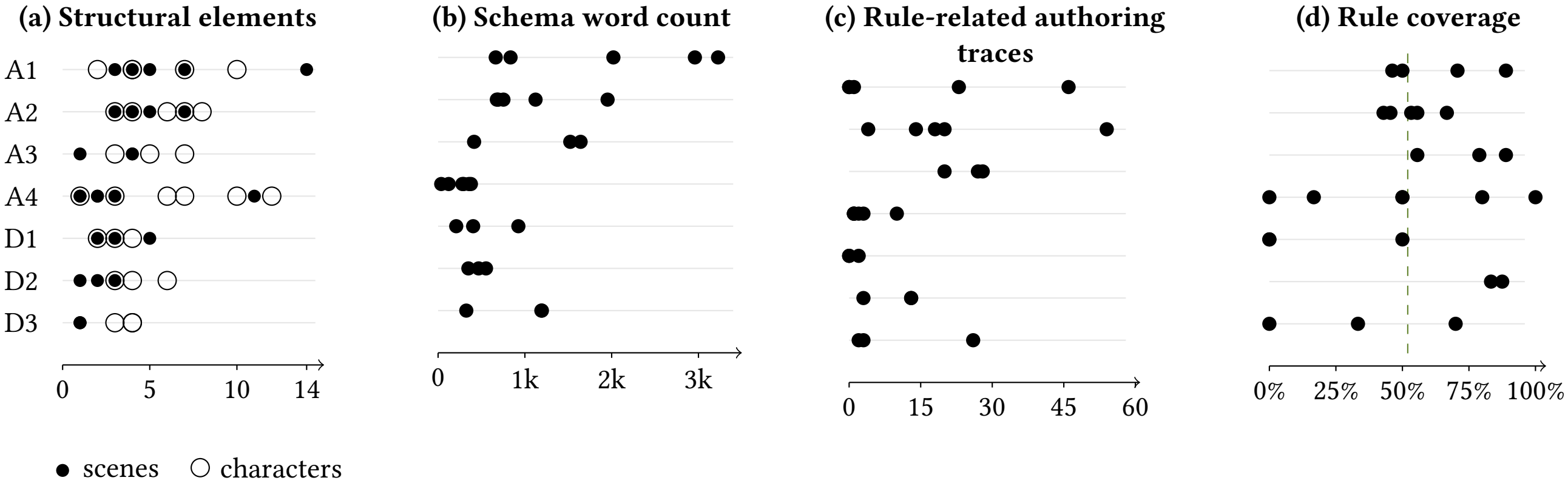

The 28 study games ranged from 1--14 scenes, 1--12 characters, 36--3,226 authored schema words, and 1--44 rules (Fig.~\ref{fig:game-diversity-control}). A1's \textit{be my hero} used 14 scenes and 44 rules to construct a branching time loop; A4's \textit{clown around} placed twelve suspects in one scene with only two rules and asked the agent to rely on custom player input; A2's \textit{OctoPirates!} treated each of an octopus's arms as separate characters and gated progression through conditions like ``use long words to convince right arms''. Different games posed different authorial needs and required different strategies.

The strategies below emerged over the course of the two months rather than appearing instantaneously. Early games shifted the agent from an \textbf{interpolator}---linking together beats of a story coherently and consistently, e.g. in a mystery puzzle game---to an \textbf{extrapolator} who is given a higher-level premise and more structural freedom. We describe the adaptations participants developed along this trajectory: constraining important outcomes, accommodating loss of low-level control, and exploiting the agent's open-ended interpretation.

\subsubsection{Constraining with Deterministic Scaffolds}

Authors concentrated effort on what they could reliably control: using verbatim scene openings and endings to anchor tone, fallback rules to ensure story progression, and explicit scene transitions to shape narratives and reintroduce authored text. These scaffolds helped narrow the uncertainty created by repeated natural language exchanges between LLM and player---constraining \textit{where} uncertainty cannot live. Rules within a scene became a major site of revision: study-game traces recorded 268 rule updates and 67 rule additions or deletions. Among the 26 played games, median rule coverage was 52\%, so about half the rules in visited scenes never fired in recorded play. Authors therefore often had to test whether it was possible to trigger conditions by playtesting scenes themselves.




Authors utilized scaffolds defensively, too: after finding that the agent could not maintain the logical consistency required by \textit{Knights'n'Knaves}, A2
used verbatim opening text to disclose and playfully ``lampshade'' the limitation---setting the player's expectations to an uncertain new medium:

\begin{quote}
    \textit{...you'll do great I'm sure. As long as all the characters play by their assigned roles and don't go off script.
    \\
    (whispering to some other narrator) hey, do you know how this thing is programmed?...they used a WHAT?! What if it hallucinates? This could go horribly wrong!}
    \\
    ---excerpt from the opening script of A2's \textit{Knights'n'Knaves}
\end{quote}

Within the story schema, authors adjusted the length and detail of their prompt-writing in line with narrative importance. To craft the ``memories'' possessed by the character Amaya in \textit{be my hero}, A1 wrote out detailed descriptions of their own childhood memories, inspired by a desire to make Amaya feel more distinctly human than other LLM-driven characters. Meanwhile, they left the text describing an arcade scene extremely sparse, and explicitly asked the agent to invent games and other details, as these aspects did not affect the plot. A3 and A2 used a similar strategy, writing with greater detail around more consequential story moments. Specificity increased the likelihood that desired material would appear, but did not guarantee a perfectly ``faithful'' execution. Authors therefore began to shift their efforts towards stories and creative goals where unpredictable narrative variation was acceptable, or even desirable. 

\subsubsection{Accommodating Loss of Low-Level Control}


Several authors accommodated uncertainty by changing the level at which they tried to exercise authorship. Authors described shifting toward authoring ``smaller'': focusing on a compact premise, mechanic, perspective, or aesthetic constraint rather than controlling prose or beats. ``Smaller'' here refers to a refocusing of creative effort, away from shaping what the final text should look like, and toward shaping the space of tolerable or desirable variability that the agent should be \textit{conditioned} to produce within. This resembles different ``levels of authorship'' identified in prior work on machine-generated text~\cite{bajohr2024writing}.

A2 argued that a compact experiment left less room for the model to diverge from intent:
\begin{quote}
    ``[Making something small] naturally counters the LLM getting further from artist intent over time. Like, if it's just a small experiment there's no space for divergence.'' ---A2
\end{quote}
A3 similarly shifted from sentence-level expectations toward prompts that hoped to inspire the model, while accepting that it would not reproduce every intended detail:
\begin{quote}
    ``The writing I put in the prompt emphasizes the perspectives, objects, or descriptions the LLM can take inspirations from, without expecting the LLM to completely match the sentences or beat-by-beat prose... this is the type of writing I'm resorting to now instead of instructional, I find that I have more control over the aesthetics of LLM output. The key is not to expect LLM to pick up on everything.'' ---A3
\end{quote}
\noindent 
Authoring ``smaller'' does not translate to literally writing less; schema length had a weak relationship with game order ($r=-.17$). A2 and A3---who most explicitly articulated this strategy---reduced their first-to-last schema lengths by only 7\% and 2\%, respectively.

\subsubsection{Exploiting Language-Level Generation}

Works created later in the engagement exemplify a shift from struggling with LLM-mediated uncertainty and over-extrapolation, toward leveraging these medium characteristics as intentional design qualities. After A4's early mystery games repeatedly exposed hidden clues, their later works \textit{band practice} and \textit{people watching} centered player-selected aesthetics and variable, improvised detail.

\begin{quote}
``\textit{band practice} was my attempt at having the LLM give options that weren't actions and tell a story that wasn't so plot-oriented.... where the player can just self-insert 
    and enjoy fluff being generated around their designated aesthetic, because the LLM sure is good at generating random fluff and riffraff. So I tried to make a story starting with just the idea that the player is in a band, and they're coming up with the band name and theme, and given the theme, the LLM will generate the rest of the story referring to their chosen band name, inventing band tees, songs, etc.''
    ---A4
\end{quote}
\noindent
These games still created dissonance---\textit{band practice} often ignored a player-chosen band aesthetic and continued from one the agent had invented---but A4's creative goals had shifted towards stories that embrace both LLM- and player-driven divergences. In \textit{clown around}, A4 left character descriptions empty so the agent would improvise a cast from names alone; playing it, A3 described feeling ``surprised how each character and what happens in the scene are largely improvised,'' concluding that the author was ``just constructing the premise, and let the LLM go wild with that premise.'' 

A1 likewise used familiar archetypes in \textit{cozy rainy day puzzles} and \textit{cute witches being cute}, treating the agent's tendency to generate recognizable stock characters and lightweight ``fluff'' as material for low-stakes aesthetic play. 

Authors also designed mechanics centering the open-ended semantic interpretation affordances of language models. In \textit{Reverse}, A2 carefully designed the rules and trigger conditions such that the system will reliably enact the semantic \textit{opposite} of the player's input action, requiring players to infer and exploit this semantic inversion to progress the story. In \textit{OctoPirates!} (Fig.~\ref{fig:octopirates}), players control an octopus by giving instructions to its arms---each of which will only obey if the player's input follows a creative language constraint. Players must write in poetry, rhyme, long words, or other prescribed styles to progress the story. In this game, the agent's tendency to misinterpret open-ended language serves as a mechanic in itself. 

\section{Discussion}

Our findings show that author-participants developed strategies to constrain, accommodate, and exploit the open-endedness of a particular model configuration in \textsc{Dramamancer}. LLM mediation reshapes the dynamics of creative agency: when a substantial portion of creative decision-making is delegated to a computational system, authors must reorient the expectations they carry over from existing practices. Leveraging the \emph{uncertainty} that arises from open-endedness and delegation as a conceptual jumping-off point, we discuss our findings' broader implications for the user experience of LLM-mediated interactions; the introduction of tools to help designers author open-ended interactions; the possibility of embracing uncertainty in interaction design, especially in circumstances of play; and the possibility of \emph{rejecting} open-ended uncertainty, especially in circumstances where it may tend to create more problems than it solves.



\subsection{Managing User Uncertainty: Sidechannels that Bypass Mediation}

\begin{figure*}
    \centering
    \includegraphics[width=0.68\linewidth]{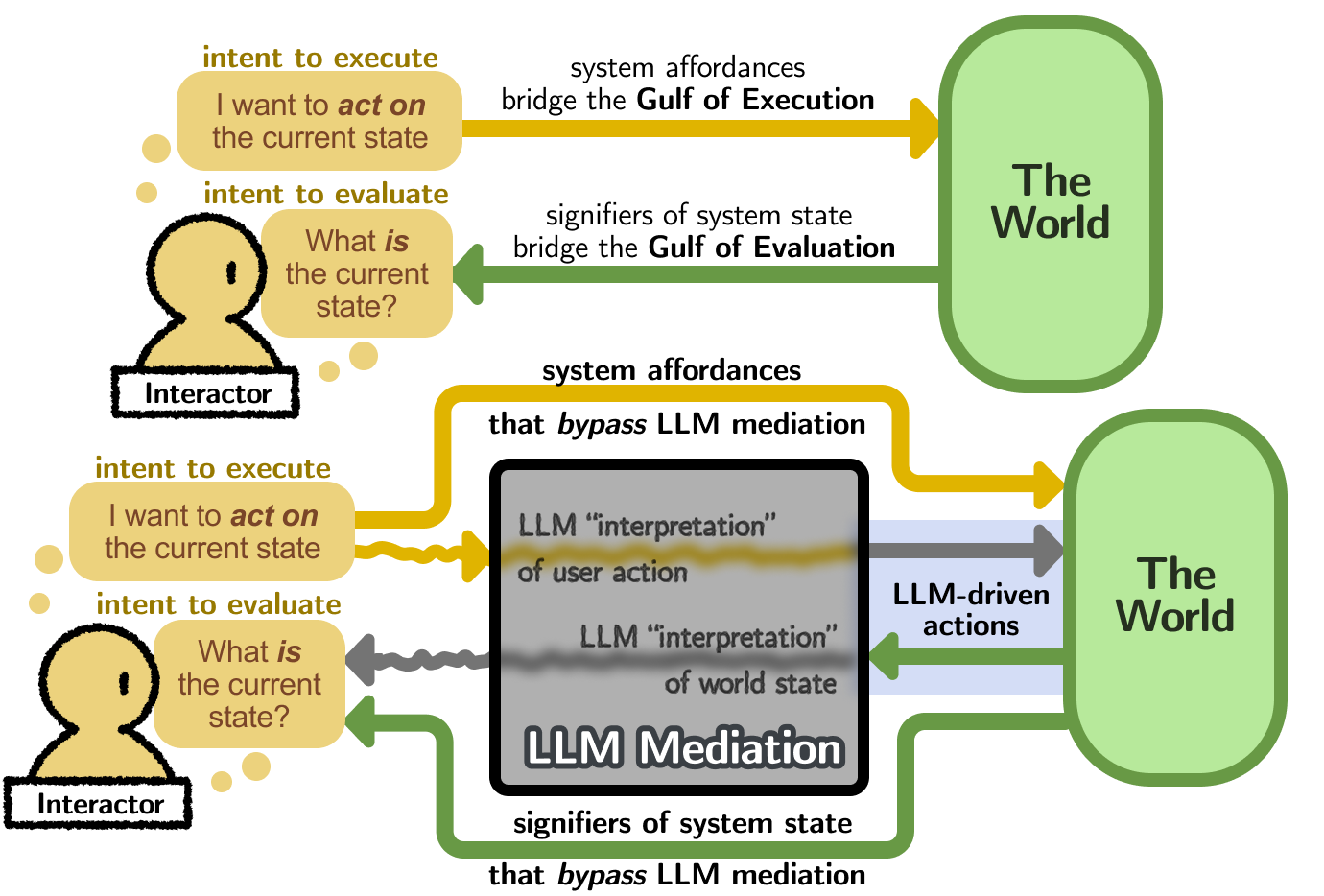}
    \caption{Above, a standard conceptualization of how systems bridge the gulfs of execution and evaluation in human-computer interaction~\cite{Gulfs,kathryn_whitenton_two_2018}.
Below, a conceptualization of how LLM mediation (the central black box)---and the open-ended inputs and outputs it affords (represented by squiggly lines)---introduce layers of interpretive uncertainty. This uncertainty can widen and complicate gulfs. Offering interface features that bypass LLM mediation can help mitigate this uncertainty, allowing interactors to act on or evaluate world state more directly and with greater confidence. }
    \Description{Two flow diagrams that share the same parts: a yellow "Interactor" figure on the left, a green "The World" box on the right, gold arrows for acting on the world, and green arrows for sensing its state. In the top diagram, the Interactor's "intent to execute" connects to The World by a gold arrow labeled "system affordances bridge the Gulf of Execution," and a green arrow returns from The World to the Interactor's "intent to evaluate," labeled "signifiers of system state bridge the Gulf of Evaluation" — a direct two-way loop. In the bottom diagram (LLM-mediated interaction), a black-bordered gray "LLM Mediation" box now sits between the Interactor and The World, containing two blurred, squiggly lines reading 'LLM "interpretation" of user action' and 'LLM "interpretation" of world state.' Both the gold execution path and the green evaluation path now split: one branch routes through the LLM Mediation box (drawn as squiggly connectors, with a "LLM-driven actions" band between the box and The World), while a parallel branch bypasses the box to reach The World or the Interactor directly, labeled "system affordances that bypass LLM mediation" and "signifiers of system state that bypass LLM mediation.}
    \label{fig:gulfsWithLLMs}
\end{figure*}

LLM mediation can both widen and complicate the gulfs of execution and evaluation~\cite{Gulfs,kathryn_whitenton_two_2018} that characterize how people iteratively attempt to interpret and act on system state in human-computer interactions. In \textsc{Dramamancer}, we observed how players acted \textit{through} an LLM-driven system to navigate game worlds and story worlds. As illustrated in Fig.~\ref{fig:gulfsWithLLMs}, we
can draw on these observations to better characterize the uncertainty a general interactor faces when taking open-ended actions on any external ``world'' \textit{through} an LLM-mediated system. The ``world'' represented here can be (and increasingly, is) the real world---such as when LLMs are used to actuate hardware devices and robots (as in AI-IoT or ``embodied AI'' applications~\cite{Liang2022CodeAP,Alsafi2025VegaLI}) or given the agency to take a wide range of actions on a user's behalf  (e.g., to shop online or book a flight~\cite{Aveni_Ply2025,Yao2022WebShopTS,Tang2024StewardNL,cheng2026mapping}).

When playing \textsc{Dramamancer} games, players and authors are aware of the agent's role as a bi-directional intermediator: players could never assess with certainty which parts of a story were ``intended'' by the human author, and which were purely improvised by the agent. This sometimes led even players who were trying to ``play along'' with an author-intended story to nevertheless steer playthroughs in wildly unanticipated directions. 
This improvisational flexibility, and the aesthetics of uncertainty and freedom it might evoke, can be useful and uniquely interesting for play---such as when \textit{Reverse} and \textit{OctoPirates!} mechanically exploited open-ended semantic interpretation. But this flexibility is needlessly costly and counterintuitive in situations where an interactor needs to act on or assess the state of the world with confidence.

In some cases, \textsc{Dramamancer} helps players bypass LLM mediation to peek into drama manager state directly, providing communicative sidechannels that help players better understand what is ``really going on''. When a rule triggers, it is visibly checked off (like a to-do list item) in the player's interface; scene transitions, too, visibly change the background, cast, and scene label. These visible cues solidify and canonicalize as a concrete state change what would otherwise appear as a fuzzy, ambiguous LLM-mediated interpretation of story progression---essentially helping players to model and explain the agent's actions by providing information about the agent's \emph{scope}~\cite{cheng2026mapping}. Future scaffolds for LLM-mediated interactions should aim to provide similar sidechannels so that users can distinguish ``mere'' improvisation from concrete updates to underlying system state. 

Further, going beyond the affordances provided by \textsc{Dramamancer}, we recommend ensuring that all such player-facing sidechannels be made explicitly authorable. \textsc{Dramamancer}, for instance, visibly distinguishes clickable \emph{hint} text (allowing the player to easily follow along with author-recommended actions, rather than typing in open-ended improvisatory text when uncertain what they should do) from unstructured LLM output---but the drama manager is also allowed to freely improvise new hints, with no way for the author to situationally disable this behavior. This caused difficulties in games like \textit{The Mist}, where generated suggestions of what to do next appeared alongside sets of explicitly authored choices (Fig.~\ref{fig:TheMist}) because A3 could not directly control which player-facing hints the system was allowed to present. Generated ``false leads'' with the appearance of author-intended hints drowned out authorial intent at key choice points and allowed players to get lost in unstructured improvisation. We thus recommend giving designers a way to ``lock down'' communicative sidechannels that directly update or signify system state when only a known-in-advance range of affordances or signifiers is meant to be available.

\subsection{Managing Designer Uncertainty: Control Mechanisms Beyond the ``System Prompt''}

Beyond the \emph{layered} uncertainty that arises from LLM mediation of an underlying state, authors of open-ended interactions must also contend with separation in \textit{time} from the consequences of their choices (authors cannot be present when the results of their design choices ultimately generate and play out) and with the inability to exhaustively anticipate all possible user actions in an open-ended input space.

Attempts to wrangle these additional forms of uncertainty may lead authors into a mode of writing progressively longer prompts, in the hope of achieving the desired agent behavior through explicit statement of every imaginable constraint. We observed this behavior in our study: as discussed in \S5.2.1, \textsc{Dramamancer} authors strategically used longer and more detailed prompt text to constrain important scenes and improve the likelihood that they would play out ``faithfully.'' However, getting LLM-mediated systems to execute ``faithfully'' in response to large chunks of pre-authored content (as in systems that ask designers to write a single, very long and detailed system prompt) can be difficult. 

Designers may thus benefit from support for decomposing specifications of intended LLM behavior into smaller, composable units with distinct functions (not unlike the effect of separating \textsc{Dramamancer}'s story schema into reusable and rearrangeable scenes, settings, and characters). As discussed by \citeauthor{Collage}~\cite{Collage}, the movement of LLM-based writing support tools toward fragmentary collage-based interfaces may be driven in part by similar forces.

In line with our prior call for explicitly authorable means of \emph{bypassing} LLM mediation (see Fig.~\ref{fig:gulfsWithLLMs}), a scaffolding that allows some fragments of an intended interaction sequence to be explicitly preserved and represented verbatim may provide authors with a way to route around the \emph{unreliable} behavior of LLMs. Though few such escape hatches were available in \textsc{Dramamancer}, authors gravitated toward heavy use of those that were---e.g., strategically leveraging the scene opening and ending lines that are presented verbatim, as reported in \S5.2.1. Preserving the ability for interaction designers working with LLMs to present some content as-is, without layers of system interpretation, can offer both designers and interactors avenues for certainty where appropriate.

Authoring tools should also go beyond offering a global ``system prompt'' for specifying general agent behavior---for instance by providing designers with the scaffolding necessary to reliably structure LLM behavior over the course of longer-term open-ended interaction trajectories. This might look like providing scaffolding for the sequencing of agent behaviors over time (as with \textsc{Dramamancer}'s story schemas)\edits{,}\deletes{ and} the conditional triggering of changes in the agent's behavior (as with \textsc{Dramamancer}'s rules)\edits{, and using the LLM as a ``fuzzy decision maker'' to link human-authored story segments (as with \textsc{Dramamancer}'s optional verbatim scene openings)}. Explicit representations of intended \emph{workflows}~\cite{AgentBuilder} may be of particular value in this regard.





Ultimately, rather than prescribing what designers should and should not be able to control, future scaffolds for open-ended interaction authoring might allow designers to create their own boundaries around agent behavior. This requires a mix of controls along the ladder of abstraction~\cite{li_beyond_2023}: system-level prompting complemented by more granular tools. In \textsc{Dramamancer}, system prompts sit alongside scene prompts, rules, and verbatim scene openings, and authors focused on different levels depending on the aims of their story. Future tools for open-ended interaction could likewise offer multiple levels of control. This flexibility could create opportunities for designers to leverage LLMs for high-level ``breadth'' production support, while still being able to step in and craft ``low-level'' details in areas of interest (see A3 and A4, who cared deeply about crafting prose and lamented the loss of control over it, as reported in \S5.1.2.) 
Several authors exploited the qualities of LLMs to craft unique experiences, where their tendency towards dearthy extrapolation and uncertainty was aligned with (or at least, orthogonal to) authorial intent. Tools supporting this accommodation of an LLM at a particular level of abstraction can help designers choose when to take advantage of the open-endedness of the material, and when to refuse it. 

\subsection{Managing Designer Uncertainty: Support for Playtesting of Intended \& Unintended Paths}

Designers’ ability to identify and achieve future possibilities depends on how well they can shape, sense, and probe the \textit{materials} of their task environment~\cite{tricaud_revisiting_2024}. In open-ended interaction authoring, because the output space is wide, authors cannot determine system behavior with certainty, and must instead develop expectations through tight edit--test cycles (\S~\ref{sec:openEndedPlay}).



In this regard, we echo prior work on LLM-mediated design-space exploration~\cite{subramonyam_bridging_2024, almeda_prompting_2024,HardToExplain}: designers need sense-making affordances to better \textit{perceive} and \textit{navigate} how their actions map \textit{through} an AI system. Manual playtesting after making changes can verify that explicitly intended interaction sequences still function as desired---but tools should also help surface unintended ones by probing overlooked potential inputs or visualizing possibility spaces~\cite{Elsewise}, perhaps building on forms of expressive range analysis visualization~\cite{ERA,ERaCA} that have previously been incorporated into tools for authors of symbolic generative pipelines~\cite{Danesh}.

Once an open-ended interactive system has been deployed, interaction traces from the live deployment can reveal recurring patterns of unanticipated or undesirable trajectories. If captured and reflected back to the designers, the designers may then be able to iterate on the system design to prune these undesirable trajectories or even ``chase play potentials''~\cite{ChasingPlayPotentials} suggested by unexpected but intriguing patterns of user behavior~\cite{Bonsai}. This suggests a live-service pattern of deployment and design in which unanticipated forms of user behavior are initially handled improvisationally by the agent, but later used to guide manual expansion of the agent's explicitly intended behavior space~\cite{gromit,Bonsai}.



\subsection{Embracing Uncertainty: Leveraging Co-Creative Play}
In media contexts, the open-endedness enabled by LLMs allows for radically participatory co-creative play. While players have always been free to imagine what happens in the gaps between distinctly authored game events, LLMs allow players to describe their actions in a way that can be interpreted by the rest of the game, moving the player's creative influence from one of interpretation to one of co-creation.

This radical freedom can push the boundaries of what designers thought were possible, sometimes turning even intentionally designed open-ended interactions into playgrounds that facilitate the emergence of refineable play potentials~\cite{ChasingPlayPotentials,Bonsai,gromit}. In \textsc{Dramamancer}, both authors and players sometimes viewed themselves as engaging in \emph{creative misuse}~\cite{CreativeMisuse}: authors might perceive themselves as ``misusing'' the drama manager or LLM affordances to construct a particular intended player experience that cuts against the apparent grain of \textsc{Dramamancer} games as a medium, while players might see themselves as ``misusing'' games by deliberately trying to derail (what they believed to be) the author's intended story. In one playthrough of A1's \textit{Lost at the UIST Demo Session!}, a player repeatedly tried to burn the demo hall, execute a virus at a research table, and otherwise collapse the conference. The drama manager reframed each attempt as occurring only in the player character's thoughts due to ``conference overwhelm'', consistently returning the player to the authored demo floor while side-stepping the detour into contemplation of arson. This scenario calls back to how the landmark open-ended interactive drama \emph{Fa\c{c}ade} was designed to engage with fairly serious themes (marital strife, dissatisfaction in the life one ought to want)~\cite{BehindTheFacade} but owes much of its ongoing cultural presence to online content creators ``misusing'' its characters as straight-man partners for improv comedy~\cite{FacadeWinkie,FacadeThompson}.

In such adversarial play contexts, the player can be seen as turning the drama manager agent into a \emph{double} agent, subverting the intentions of the agent's original designer. However, designers of playful interactions can also explicitly \emph{embrace} the aesthetic of misuse by creating game mechanics founded on the premise that the player will try to subvert the agent's intentionally limited capabilities. A number of existing successful AI-based games take this approach~\cite{1001Nights,Blabrecs,TensorTrust}.

More generally, co-creativity between designer and user can enable safe forms of playing with boundaries and deviating in unexpected ways from a designer's vision of how their system was ``meant to'' work. There are long-established design traditions around tabletop roleplaying games concerning how to establish ``Magic Circle'' boundaries delimiting what is and isn't allowed in spaces of co-creative play, sometimes involving explicitly defined safety tools and pre-agreed guardrails~\cite{TTRPGsAsPCG}. We believe this craft knowledge can serve as a useful starting point when designing authoring experiences for open-ended digital media.

\subsection{Rejecting Uncertainty: Avoiding LLM Mediation}

In line with existing research on the difficulty of prompting systems to perform desired behavior reliably~\cite{WhyJohnnyCantPrompt, zamfi_herdingAIcats2023, subramonyam_bridging_2024}, we found that ``natural'' language does not simplify design or evaluation. Open-endedness introduces uncertainty for both designers and end-users. A material understanding of this medium includes a sense of the goals an LLM should \textit{not} be expected to support.

We observed a shift in our study from treating the model as an unreliable \emph{interpolator}---meant to connect pre-authored beats, prose, and secrets coherently---to treating it as a flexible \emph{extrapolator} of premises, aesthetics, and semantic constraints. Prompting-as-instruction failed where authors needed to control the specifics of content: hidden clues in A4's mysteries, mutually exclusive choices in \textit{The Mist}, and the logical roles of \textit{Knights'n'Knaves}. Conditioning a space of potentials worked better: empty character descriptions in \textit{clown around}, compact language mechanics in \textit{Reverse} and \textit{OctoPirates!}, and fluff premises in \textit{band practice} and \textit{cute witches being cute} asked the model to generate \emph{from} an authored constraint rather than to fill the gaps \emph{between} authored moments.

However, while open-endedness can certainly lead to many fruitful interactions, it also requires a good deal of additional work from the developer. Using a language model will naturally increase the degree of open-endedness, so designers should consider whether that is a property they desire at all. If designers find that, rather than confronting the problem of designing open-endedness, they are trying to get users to follow a delimited set of paths, they should reconsider whether open-endedness (and by extension, the use of a language model) is actually what they want out of their system. The same distinction appears outside interactive narrative in high-stakes interactive environments such as customer support or healthcare triaging, where LLM mediation---and the uncertainty it brings---may be particularly risky to introduce. 

\section{Conclusion}

\setlength{\epigraphwidth}{0.9\linewidth}

\epigraph{In the name of ``progress'' our official culture is striving to force the new media to do the work of the old. These are difficult times because we are witnessing a clash of cataclysmic proportions between two great technologies. [...] This clash naturally occurs in transitional periods.}{---\citeauthor{fiore1967medium}, \textit{The Medium is the Massage} (1967)~\cite{fiore1967medium}}
\noindent
In this paper we explored a form of LLM-driven open-ended authorship through \textsc{Dramamancer}, an authoring tool for LLM-mediated interactive narrative games. Across an eight-month public deployment, hundreds of users authored, revised, shared, and played interactive narratives directed by \emph{drama manager} agents. Traces of user behavior reveal highly iterative authoring practices and play experiences in which the boundary between author-intended structure and model improvisation was often difficult to discern. We complemented this deployment with a two-month study of seven interactive narrative authors. Over time, authors adapted strategies to determine where control was needed and constrain, accommodate, and exploit the agent accordingly. Our findings and analysis suggest that designing with LLM mediation requires developing new expectations, and structures, for control of open-ended, intermediated interactions. \edits{In particular, we found that means of \emph{bypassing} LLM mediation---perhaps even using LLMs exclusively for ``fuzzy decision-making'' about the presentation of fully human-authored possibilities---were both desired by authors and insufficiently available in current authoring tools for open-ended AI-mediated experiences, suggesting potential future improvements to authoring tool design.} As agents are increasingly used to mediate interactions in a wide variety of domains, the takeaways from this deep engagement with open-ended narratives in \textsc{Dramamancer} contribute to a vision of interaction design authoring systems in which designers are empowered to more confidently sensemake spaces of LLM-mediated uncertainty---as well as to constrain where it belongs.
\bibliographystyle{ACM-Reference-Format}
\bibliography{references}


\appendix

\onecolumn

\section{Appendix}
\subsection{Researcher-Participants and Games Created in \textsc{Dramamancer} Authorship Study}
\label{appendix:games}

\newlength{\gameswd}
\newcolumntype{L}[1]{>{\raggedright\arraybackslash}p{#1}}

\newenvironment{gamestable}{%
  \small
  \setlength{\tabcolsep}{5pt}%
  \setlength{\LTleft}{0pt}%
  \setlength{\LTright}{0pt}%
  \setlength{\extrarowheight}{2pt}
  \renewcommand{\arraystretch}{1.2}%
  \setlength{\gameswd}{\dimexpr\textwidth-4\tabcolsep-3\arrayrulewidth\relax}%
  \longtable{|L{0.24\gameswd}|L{0.76\gameswd}|}
  \hline
  \rowcolor[gray]{0.9}
  \textbf{Name of Game / Narrative} & \textbf{Intent or Objective + Reflections} \\ \hline
  \endhead
  \multicolumn{2}{r}{\footnotesize\itshape Continued on next page} \\
  \endfoot
  \endlastfoot
}{\endlongtable}

\makeatletter
\newcommand{\gamesauthor}[1]{%
  \par
  \ifdim\dimexpr\pagegoal-\pagetotal\relax<10\baselineskip \newpage\fi
  \subsubsection{#1}%
  \if@noskipsec\leavevmode\par\nobreak\fi}
\makeatother

\gamesauthor{by Shm Garanganao Almeda (A1)}
\begin{gamestable}
The Ride of the Century!
& Adapt an existing TTRPG campaign story in Dramamancer to learn how to use the system; see if it would ``play'' in a similar way
\\ \hline

Lost at the UIST Demo Session!
& Create a showcase experience where players can freely visit a number of different characters from a central story ``lobby''
\\ \hline

be my hero
& A meta-narrative that comments on the medium itself, this story is modeled after a stereotypical romantic visual novel, with two twists: 1. every path where the player attempts to pursue Amaya (the ``love-interest'' character) should result in her death, making a ``happy ending'' with her unattainable, and 2. Amaya can become ``aware'' that she is being directed by an LLM, inviting the player to question the depth and meaning of her character and story. Inspired by Paper Dino Software's Save the Date.~\cite{SaveTheDate}
\\ \hline

cozy rainy day puzzles
& A light, ``fluffy'' stock-character story with a generically familiar, but comforting plot; intentional ``slop''
\\ \hline

cute witches being cute
& A light, ``fluffy'' and self-indulgent ``interactive fanfiction'' that allows players to have simple interactions with characters and settings derived from the Touhou Project video game series.
\\ \hline
\end{gamestable}

\gamesauthor{by Nicholas Jennings (A2)}
\begin{gamestable}
Reverse
& A dungeon adventure game. Attempted to create a ``mechanic'' in the input space to force the player to critically inspect / interact with the LLM output: the protagonist always does the opposite of the player's input action. Discovered that, since the only way to trigger state changes is via user input, all mechanics must be expressed via the rule triggers.
\\ \hline

Octo-Pirates!
& The player takes the role of the head of an octopus that, to take any action, must convince their arms. Attempted to create a ``mechanic'' in the input space to force the player to critically inspect / interact with the LLM output: the player must alter their prose to a given style (poems, purple prose, motivational speech) in order to perform any game state-changing actions. This was successful - The ``mechanic'' implementation simply requires appending 1 of 3 prefixes to each rule, and since input always requires user effort, even basic tasks like moving around become interesting challenges for the player.
\\ \hline

Robots
& The player has a day to prepare to defend against a robot attack, and then must survive the night. Attempted to simplify the state space, so that the only meaningful interaction left was with the LLM. The LLM was surprisingly good at keeping the stakes high, but struggled with tone.
\\ \hline

Knights 'n' Knaves
& First attempt at a secret-based story, and an exploration on how well the LLM can implement boolean logic puzzles. The LLM was ultimately unsuccessful at implementing the logic puzzles.
\\ \hline

What was your name again?
& Second attempt at a secret-based story; The player is at a party and must uncover another character's name without revealing to the character that they have forgotten it. Since new secrets can't be generated at runtime (at least for the state machine), there's a lack of replay-ability.
\\ \hline
\end{gamestable}

\gamesauthor{by Hongwei Zhou (A3)}
\begin{gamestable}
The Mist
& A Silent-Hill-esque game centered around a supernatural force called The Mist that rematerializes a character's past and insecurities. Pieces of information about the protagonist are hidden in different creatures, creating a nonlinear story experience where the protagonist's lore can only be revealed gradually through iterative gameplay. Experienced a lot of clashing between expectations from authoring INs in Twine or Ink vs.\ what was possible in Dramamancer.
\\ \hline

Ms. Downer in the Gallery
& Experimenting with combining prompts in different places to create variations in the text; more of a humorous text experience based on a joke from an SNL skit than a story. Found the text quite funny to read.
\\ \hline

Fire as Far as the Eyes Can See
& A major story game in a war setting, exploring themes about warrior culture, military culture, what it (cynically) means to be part of a larger cause, and the general feeling of alienation. Authored more choices to avoid allowing the LLM to generate and suggest additional choices to the player. Tried to have a kind of maze-like structure, but found the system didn't support that same kinds of complex state transitions as in Twine. Found they were much more comfortable with what to ``expect'' --- writing without expecting the LLM to pick up on everything, instead treating writing as inserting a perspective or specific angle of depiction for the LLM to riff off of --- but still uncomfortable with LLM being too creative, e.g., creating rules or additional choices.
\\ \hline
\end{gamestable}

\gamesauthor{by Isabel Li (A4)}
\begin{gamestable}
writer's block
& The main character is a writer with writer's block who interacts with characters that each represent different aspects of writing (plot, language, etc.) Through interactions interrogating the relationships between the writer and their craft, the player can gradually uncover the writer's recent experiences with grief and how this impacts their practice. However, slowly revealing the underlying grief plot (and achieving the emotional nuance intended here) was difficult to achieve; the LLM would quickly and loudly reveal this information.
\\ \hline

clown around
& A big-top murder mystery game that the player can only solve by navigating the LLM-generated actions as ``fog'' --- Users can only get real clues through custom input (rather than clicking on the generated actions) to demonstrate the power of the LLM's infinite appetite for creating a real choose-your-own-adventure. However, the LLM ultimately fails to hide ``critical clues'' that should only be unlocked by custom input, and fails to only suggest ``meaningless'' actions --- ultimately demonstrating the LLM's inability to keep secrets or follow ``meta'' instructions.
\\ \hline

until proven guilty
& A school murder mystery game where the LLM should direct suspicion to other characters who are not the culprit and execute a time loop if the player fails to identify the murderer. This attempt failed after the LLM's suggested actions would ultimately still lead to the true culprit, and the LLM could not follow the meta-instructions of subtly changing the story if the player arrived at the first scene again via the ``loop''.
\\ \hline

parry-riposte
& The player is in a fencing match and makes minute decisions or actions that occur over five seconds of time in-story. This story is inspired by the LLM's waffling prose, and the irony of this narration style in a quick action scene.
\\ \hline

band practice
& An attempt at having the LLM facilitate player choices that are not so action or plot oriented, instead allowing the player to customize the aesthetics of the game through the custom input. The player is in a band and gets to choose the band name, mascot, merch design, etc. However, the LLM would not generate aesthetic ``fluff'' or follow the aesthetics chosen by the player when describing the rest of the story; it instead redirected the player to one of its available band aesthetic suggestions, and the player trying to bring up the topic again results in their bandmate characters getting frustrated or moving on to the next scene.
\\ \hline

people watching
& The player sits at a park and observes a lot of interesting people, who should be infinitely different and variable with each playthrough.
\\ \hline
\end{gamestable}

\gamesauthor{by Yuqian Sun (D1)}
\begin{gamestable}
Breaking Bad but for Magical PhD
& Initially a remix that cast ``Breaking Bad'' characters in a mahou shoujo context, that, after taking suggestions from the Quickstart authoring agent and inspiration from generated visual assets, ultimately became a mahou shoujo anime-style game inspired by Breaking Bad's setting.
\\ \hline

Herlock Sholmes Romance
& An interactive Sherlock fanfiction, with sapphic characters. After finding it difficult to author a natural romantic relationship growth within a short game, became focused on the scene where the characters meet.
\\ \hline

Whiskers: 90s Mystery Cat
& A small game featuring a newly sentient cat solving mysteries in a 90s living room.
\\ \hline
\end{gamestable}

\gamesauthor{by Melissa Roemmele (D2)}
\begin{gamestable}
The Heist
& A story generated with the Quickstart authoring agent based on this headline, ``Two masterpieces by artist Edvard Munch have been recovered two years after they were stolen from an Oslo museum,'' then manually ``fictionalized'' and edited to create different branching story paths: a somewhat anti-climactic short path if the player chooses not to steal the paintings that encourages replaying, a longer path where the player steals the paintings and is pursued by authorities, and a path triggered by the thief betraying their accomplice. Demonstrates how a relatively simple schema can map to diverse playthroughs.
\\ \hline

The Shutdown
& Inspired by a blog post by Anthropic describing crafting a fictional scenario that causes Claude to engage in blackmail, structured in the form of emails between employees at a company. Manually adapted this scenario as the scene description, to create a Dramamancer story where the player character is an AI system reading the non-player characters' emails. The story schema is extremely thin - it just consists of a list of characters and a single scene.
\\ \hline

The Last Hour of Alex
& This story has the same premise as ``The Shutdown'' above, but the schema was generated by Claude instead of manually authored. The resulting schema is longer and more detailed than The Shutdown; ultimately liked this version better, possibly as an outcome of the schema having more structure.
\\ \hline
\end{gamestable}

\gamesauthor{by Yi Wang (D3)}
\begin{gamestable}
Navigating Cat Social Dynamics
& A simple story about cats to test rule conditions about NPC behaviors rather than player actions, and test if the simple LLM rule-checking system can handle conditions with logical connectives (e.g., AND, OR). Found that a simple LLM call does not succeed at this reliably.
\\ \hline

Frankenstein's Ugly Duckling
& A psychological murder mystery where the ending can be interpreted in many ways, testing a complex event network with rule condition dependencies, and figuring out a way to handle keeping secrets. Found that secrets should be held in rules instead of interpretable global context material (scene setting, character setting, etc.) and that the discrepancy between human and LLM's ``understanding'' of word semantics can be annoying --- it is hard to determine the right level of specificity to use when describing rule conditions.
\\ \hline

Frankenstein's Ugly Duckling (Randomized Murderer)
& An attempt at a procedurally generated murder mystery where the LLM randomly selects a character to be the true murderer, and creates evidence that hint at the true murderer, does not directly tell the player who the true murderer is. The LLM was asked to remind itself who the murderer is and what evidence has already come up, to be consistent on this information. Found that it was difficult for the LLM to achieve this consistency reliably, even when it is asked to remind itself every turn; the facts accumulate distortion until they eventually deviate entirely (story drift). Additionally, it is difficult to write rules that reliably generate specific aspects without a form of parameterization, and the LLM-generated ``evidence'' was frequently too obvious.
\\ \hline
\end{gamestable}

\end{document}